\documentclass[11pt]{article}
\usepackage{complexity}

\usepackage[english]{babel}
\usepackage[utf8x]{inputenc}
\usepackage[T1]{fontenc}
\usepackage{enumitem}
\usepackage[margin=1.in,marginparwidth=1.75cm]{geometry}

\usepackage{algorithm}
\usepackage{amsmath}
\usepackage{amsfonts}
\usepackage{graphicx}
\usepackage{amsthm}
\usepackage{amssymb}
\usepackage{dsfont}
\usepackage{bbm}
\usepackage{algorithm}
\usepackage{algpseudocode}

\usepackage[T1]{fontenc}
\usepackage{microtype}          %
\usepackage[full]{textcomp}

\usepackage{lipsum}
\usepackage{xspace}
\usepackage{relsize}
\usepackage{framed}
\usepackage{xcolor}
\usepackage{graphicx}
\usepackage{multirow}
\usepackage{subcaption}
\usepackage{float}

\usepackage[colorinlistoftodos]{todonotes}
\usepackage[colorlinks=true, allcolors=blue]{hyperref}
\usepackage{cleveref}

\newtheorem{observation}{Observation}
\newtheorem{theorem}{Theorem}

\newtheorem{lemma}{Lemma}
\newtheorem{corollary}{Corollary}

\theoremstyle{remark}

\theoremstyle{definition}

\def\final{1}  % set this to 1 to get a comment-free version
\def\iflong{\iffalse}
\ifnum\final=0  %namely if we allow comments in the output

\newcommand{\knote}[1]{{\color{blue}[{Karthik: \bf #1}]\marginpar{\color{blue}*}}}
\newcommand{\znote}[1]{{\color{purple}[{Weihao: \bf #1}]\marginpar{\color{purple}*}}}
\newcommand{\cnote}[1]{{\color{magenta}[{Chandra: \bf #1}]\marginpar{\color{magenta}*}}}
\else % in this case [final=1] we don't want any comments to show
\newcommand{\knote}[1]{}
\newcommand{\znote}[1]{}
\newcommand{\cnote}[1]{}
\fi  %ok, we're done with defining comment macros
\usepackage{float}
\usepackage{booktabs}
\usepackage{multirow}
\usepackage{thmtools} 
\usepackage{thm-restate}
\usepackage{lipsum}

\newif\ifdraft
\draftfalse

\title{Almost Tight Approximation Algorithm for Group Steiner Tree}

\begin{document}
\author{Qingyun Chen\thanks{University of California, Santa Cruz. Email: {\tt qingyun.chen152@gmail.com}. 
%Supported in part by NSF grants CCF-2423106, CCF-2537126, and CCF-2535599.
}
\and Weihao Zhu\thanks{University of Illinois, Urbana-Champaign. Email: {\tt weihaoz3@illinois.edu}. Supported in part by NSF grant CCF-2402667.}
}
\date{}
\maketitle

\pagenumbering{gobble}
\begin{abstract}
In the Group Steiner Tree problem, we are given an undirected graph on $n$ vertices with nonnegative edge costs and $q$ groups of vertices. The goal is to find a minimum-cost tree containing at least one vertex from each group. 
The best previously known polynomial-time approximation guarantees on general graphs were $O(\log^2 n\log q)$ and $O(\log n\log^2 q)$. These bounds follow by combining the $O(\log n)$-distortion probabilistic tree embedding of Fakcharoenphol, Rao, and Talwar~\cite{FRT04} with the approximation algorithms for tree instances in~\cite{GKR00} and~\cite{HKKSW07}, respectively. On the hardness side, Halperin and Krauthgamer~\cite{HK03} showed that, for every fixed $\delta>0$, there is no polynomial-time $O(\log^{2-\delta} q)$-approximation even on trees, unless $\mathsf{NP}\subseteq\mathsf{ZTIME}(n^{\operatorname{polylog}(n)})$.

In this work, we derive an improved approximation algorithm for Group Steiner Tree. For every fixed $0<\varepsilon\leq 1$, the approximation ratio is
\[
    O\left(
        \frac{\log^{1+\varepsilon} n \log q}
             {\varepsilon \log\log n}
    \right).
\]
Our algorithm is deterministic and runs in time $n^{O(1/\varepsilon)}\operatorname{poly}(q)$. The proof was discovered by GPT-6.3 Astra.
\end{abstract}

\newpage
\tableofcontents

\newpage
\pagenumbering{arabic}
\section{Introduction}\label{sec:introduction}

In the \emph{Group Steiner Tree} problem (GST), we are given an undirected graph $G=(V,E)$ with nonnegative edge costs $c:E\to\mathbb{R}_{\geq 0}$ and $q$ groups $S_1,\ldots,S_q\subseteq V$. The goal is to find a tree $T$ in $G$ of minimum cost $c(T)=\sum_{e\in E(T)}c(e)$ such that $V(T)\cap S_i\neq\emptyset$ for every $i\in[q]$. In the rooted version, the tree must also contain a prescribed root vertex $r$.
The rooted and unrooted versions of GST are equivalent for the approximation guarantees. Indeed, a rooted instance with root $r$ reduces to an unrooted instance by adding the singleton group $\{r\}$. Conversely, since every feasible tree intersects each group, we can fix an arbitrary group, run the rooted algorithm with each of its vertices as the root, and return the cheapest solution obtained without any loss in the approximation ratio. Therefore, we focus on the rooted version throughout this 
paper. We let $n=|V|$ and denote the cost of an optimal solution by $\mathrm{OPT}$.

GST was introduced by Reich and Widmayer~\cite{RW89}, motivated by VLSI design, and it contains two classical problems as special cases. When every group is a singleton, GST is the Steiner Tree problem. When $G$ is a star centered at $r$, every leaf represents the set of groups that contain it, and buying edges of the star amounts to solving an instance of weighted Set Cover. Consequently, GST inherits the logarithmic inapproximability of Set Cover~\cite{Fei98,DS14}. On general graphs, these two difficulties interact. The choice of a representative for one group affects the cost of connecting many other groups, and even a long path to a representative may be worth buying if most of the path can be shared.

Garg, Konjevod, and Ravi~\cite{GKR00} obtained the first polylogarithmic approximation for GST. Their algorithm first approximates the input metric by a distribution over tree metrics~\cite{Bar96} and then solves the problem on a tree by rounding a flow-based linear program. Their rounding algorithm achieves an $O(\log n\log q)$-approximation on trees and can be derandomized~\cite{CCGG98}. Subsequently, Halperin, Kortsarz, Krauthgamer, Srinivasan, and Wang~\cite{HKKSW07} presented an $O(\log^2 q)$-approximation for GST on hierarchically well-separated trees (HSTs), obtained jointly with Gupta and Ravi. Combined with the $O(\log n)$-distortion probabilistic tree embedding of Fakcharoenphol, Rao, and Talwar~\cite{FRT04}, these results yield approximation ratios of $O(\log^2 n\log q)$ and $O(\log n\log^2 q)$, respectively, on general graphs. On the hardness side, Halperin and Krauthgamer~\cite{HK03} proved that, for every fixed $\delta>0$, GST admits no $O(\log^{2-\delta}q)$-approximation, even on trees, unless $\mathsf{NP}\subseteq\mathsf{ZTIME}(n^{\operatorname{polylog}(n)})$, that is, unless every problem in $\mathsf{NP}$ admits a Las Vegas algorithm with quasi-polynomial expected running time.

When $n$ and $q$ are polynomially related, the best previously known approximation guarantee for GST on general graphs is $O(\log^3 q)$, leaving a gap of roughly one logarithmic factor between the upper and lower bounds. Interestingly, this additional logarithmic factor arises entirely from the distortion incurred by the reduction to trees. Moreover, probabilistic embeddings into trees must incur distortion $\Omega(\log n)$ in general~\cite{Bar96}. This naturally leads to the following question, explicitly raised by Chekuri, Even, and Kortsarz~\cite{CEK06}.

\begin{quote}
    \emph{Can we obtain an improved approximation for Group Steiner Tree on general graphs by avoiding the reduction to trees and working directly on the input graph?}
\end{quote}

\subsection{Our Results}\label{sec:results}

We answer this question affirmatively. We give a deterministic polynomial-time approximation algorithm for GST that works directly on the input graph and saves almost a full logarithmic factor over the previous approximation guarantee.\footnote{Throughout the paper, we assume that edge costs are rational numbers whose binary encoding lengths are polynomial in $n$ and $q$. For arbitrary rational edge costs, the factor $\operatorname{poly}(q)$ in our running-time bounds can be replaced by $\operatorname{poly}(\mathcal{L})$, where $\mathcal{L}$ denotes the binary encoding length of the input.}

\begin{theorem}\label{thm:main}
For every fixed $0<\varepsilon\leq 1$, there is a deterministic algorithm for Group Steiner Tree that runs in time $n^{O(1/\varepsilon)}\operatorname{poly}(q)$ and achieves an approximation ratio of
\[
    O\left(
        \frac{\log^{1+\varepsilon} n \log q}
             {\varepsilon \log\log n}
    \right).
\]
\end{theorem}

In particular, when $n$ and $q$ are polynomially related, our algorithm achieves an $O_{\varepsilon}(\log^{2+\varepsilon} q/\log\log q)$-approximation. This almost matches the hardness result of Halperin and Krauthgamer~\cite{HK03}.

\subsection{Related Work}\label{sec:related}

\paragraph{Steiner Tree.}
The classical Steiner Tree problem is one of the most extensively studied problems in network design. A simple $2$-approximation algorithm computes a minimum spanning tree on the terminals in the shortest-path metric~\cite{KMB81}. The approximation guarantee follows by doubling the edges of an optimal Steiner tree and shortcutting the resulting Euler tour to obtain a tour of the terminals. Following a sequence of improvements, Byrka, Grandoni, Rothvo{\ss}, and Sanit{\`a}~\cite{BGRS13} obtained a $(\ln 4+\varepsilon)$-approximation for every fixed $\varepsilon>0$ via iterative randomized rounding. On the hardness side, Chleb{\'i}k and Chleb{\'i}kov{\'a}~\cite{CC08} showed that approximating Steiner Tree within a factor of $96/95$ is NP-hard.

\paragraph{Group Steiner Tree on trees.}
The algorithm of Garg, Konjevod, and Ravi~\cite{GKR00} rounds a flow-based linear programming relaxation while preserving the marginal probability of selecting each edge. For maximum group size $s$, their algorithm achieves an $O(\log s\log q)$-approximation. Chekuri, Even, and Kortsarz~\cite{CEK06} developed a combinatorial approximation algorithm based on a recursive greedy approach. Halperin, Kortsarz, Krauthgamer, Srinivasan, and Wang~\cite{HKKSW07} established an $\Omega(\log^2 q)$ integrality gap for the standard flow-based relaxation, even on HSTs, matching the $O(\log^2 q)$ upper bound for this class of instances.

\paragraph{Directed Steiner Tree.}
GST admits an approximation-preserving reduction to Directed Steiner Tree (DST). We replace every undirected edge by two oppositely directed arcs of the same cost and introduce a terminal for each group, with a zero-cost arc from every member of the group to its corresponding terminal. The resulting DST instance has $q$ terminals and the same optimal value as the original GST instance.

Building on the height-reduction technique of Zelikovsky~\cite{Zel97}, Charikar, Chekuri, Cheung, Dai, Goel, Guha, and Li~\cite{CCCDGGL99} gave an $O(k^\varepsilon)$-approximation for DST in polynomial time for every fixed $\varepsilon>0$, where $k$ denotes the number of terminals, as well as a polylogarithmic approximation in quasi-polynomial time. Rothvo{\ss}~\cite{Rot11} and Friggstad, K{\"o}nemann, Kun-Ko, Louis, Shadravan, and Tulsiani~\cite{FKKLST14} obtained polylogarithmic approximation guarantees in quasi-polynomial time by applying lift-and-project hierarchies to the standard flow-based relaxation. Subsequently, Grandoni, Laekhanukit, and Li~\cite{GLL19} and Ghuge and Nagarajan~\cite{GN22} obtained an $O(\log^2 k/\log\log k)$-approximation in quasi-polynomial time. Through the reduction above, these results imply an $O(\log^2 q/\log\log q)$-approximation for GST in quasi-polynomial time.

\paragraph{Submodular Orienteering and Recursive Greedy Algorithms.}
Our work is closely related to the Submodular Orienteering problem, in which the goal is to find a walk between two prescribed endpoints that maximizes a monotone submodular function of the set of visited vertices, subject to a length budget. Chekuri and P{\'a}l~\cite{CP05} developed a recursive greedy algorithm for this problem that guesses a midpoint of an optimal walk and recursively constructs the two subwalks. By observing that the number of distinct groups visited by a walk is a monotone submodular function of its visited vertices, they obtained an $O(\log^2 q)$-approximation for GST in quasi-polynomial time.

The idea of recursively decomposing an optimal solution also plays a central role in the work of Grandoni, Laekhanukit, and Li~\cite{GLL19}, who encode the possible recursive decompositions of a directed Steiner tree in an auxiliary tree of quasi-polynomial size. Our approach draws inspiration from both lines of work. We encode recursive decompositions of walks in a single directed acyclic graph. The main technical challenge is to keep this graph polynomial in size while preserving an inexpensive walk that visits every group.

\paragraph{Organization.}
We give an overview of the techniques in Section~\ref{sec:overview}. Section~\ref{sec:preliminaries} introduces notations and preliminaries. In Section~\ref{sec:prices}, we introduce the notion of price and establish its key properties. We use these prices in Section~\ref{sec:dag} to construct an auxiliary directed acyclic graph of polynomial size whose source-to-sink paths represent closed walks in the original graph. The main technical contribution of this paper appears in Section~\ref{sec:structure}, where we show that the auxiliary graph contains a path of cost $O(\mathrm{OPT})$ certifying every group. Section~\ref{sec:lp} presents a flow-based linear programming relaxation on the auxiliary graph and a deterministic rounding algorithm. Finally, Section~\ref{sec:proof} combines these results to prove Theorem~\ref{thm:main}.

\section{Technical Overview}\label{sec:overview}

In this section, we present the main ideas behind our algorithm and its analysis.

\subsection{From Trees to Closed Walks}\label{sec:overview-walks}

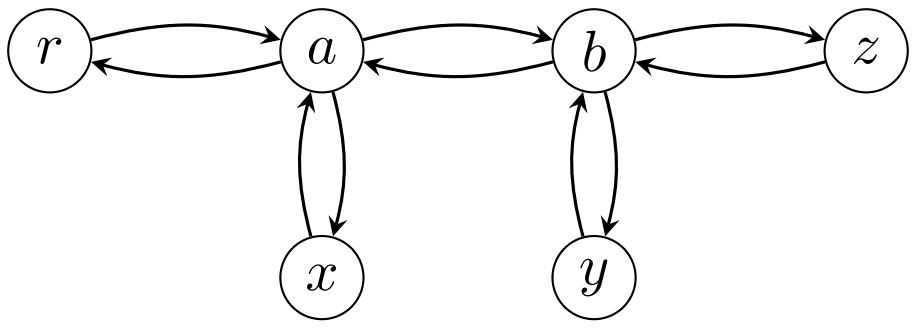
\begin{figure}[htbp]
    \centering
    \begin{tikzpicture}[
        vertex/.style={
            circle, draw, minimum size=5.5mm, inner sep=0pt
        },
        >=stealth,
        blackarc/.style={->, black, semithick}
    ]
        \node[vertex] (r) at (0,1.5) {$r$};
        \node[vertex] (a) at (1.8,1.5) {$a$};
        \node[vertex] (b) at (3.6,1.5) {$b$};
        \node[vertex] (x) at (1.8,0) {$x$};
        \node[vertex] (y) at (3.6,0) {$y$};
        \node[vertex] (z) at (5.4,1.5) {$z$};

        \foreach \i/\j in {r/a,a/x,a/b,b/y,b/z}{
            \draw[blackarc] (\i) to[bend left=15] (\j);
            \draw[blackarc] (\j) to[bend left=15] (\i);
        }
    \end{tikzpicture}
    \caption{Doubling the five edges of a rooted tree yields the Euler tour $r\to a\to x\to a\to b\to y\to b\to z\to b\to a\to r$.}
    \label{fig:euler-tour}
\end{figure}

We use the term $(u,v)$-walk to denote a walk from $u$ to $v$. Let $T^*$ be an optimal solution to the GST instance. Doubling every edge of $T^*$ yields an Euler tour starting at $r$, which is an $(r,r)$-walk of cost $2\mathrm{OPT}$ that visits every group (see Figure~\ref{fig:euler-tour}). Conversely, given a collection of $(r,r)$-walks that collectively visit every group, an arbitrary spanning tree of their union is a feasible solution of cost at most their total length. Therefore, it suffices to find a
collection of inexpensive $(r,r)$-walks that collectively visit every group.

\subsection{Encoding a Walk}
\label{sec:overview-encoding}

Suppose for the moment that we are given an $(r,r)$-walk $W$. A natural way to encode $W$ is to specify several intermediate vertices that partition $W$ into a collection of shorter walks, and then recursively encode each of these walks.

Let $d$ denote the shortest-path metric of the input graph. We refer to the task of constructing a $(u,v)$-walk as a \emph{request} $(u,v)$. Starting with the request $(r,r)$, we consider the following two operations for each request $(u,v)$.

\begin{enumerate}
    \item \textbf{Finish (base case).} Specify a vertex $z\in V$ and take a shortest path from $u$ to $z$, followed by a shortest path from $z$ to $v$. The resulting walk has cost $d(u,z)+d(z,v)$ and visits every group containing $z$.

    \item \textbf{Split (recursive step).} Specify a sequence of intermediate vertices $w_1,\ldots,w_k$ and recursively construct walks for the following $k+1$ requests:
    \[
        (u,w_1),\ (w_1,w_2),\ \ldots,\ (w_{k-1},w_k),\ (w_k,v).
    \]
    Concatenating these walks in order gives a $(u,v)$-walk.
\end{enumerate}

\begin{figure}[htbp]
    \centering
    \begin{tikzpicture}[
        >=stealth,
        request/.style={
            draw, rounded corners=2pt,
            minimum width=1.4cm,
            minimum height=0.7cm,
            inner sep=3pt
        },
        operation/.style={font=\small},
        edge/.style={->,semithick}
    ]
        \node[request] (root) at (0,0) {$(r,r)$};

        \node[request] (left) at (-2,-1.5) {$(r,a)$};
        \node[request] (right) at (2,-1.5) {$(a,r)$};

        \node[request] (rl) at (0.4,-3) {$(a,b)$};
        \node[request] (rr) at (3.6,-3) {$(b,r)$};

        \draw[edge] (root) -- (left);
        \draw[edge] (root) -- (right);
        \draw[edge] (right) -- (rl);
        \draw[edge] (right) -- (rr);

        \node[operation, right=3pt] at (root.east)
            {Split at $a$};
        \node[operation, right=3pt] at (right.east)
            {Split at $b$};

        \node[operation, below=4pt] at (left.south)
            {Finish through $x$};
        \node[operation, below=4pt] at (rl.south)
            {Finish through $y$};
        \node[operation, below=4pt] at (rr.south)
            {Finish through $z$};
    \end{tikzpicture}
    \caption{A recursive encoding of the Euler tour in Figure~\ref{fig:euler-tour}. The three leaves, from left to right, represent the walks $r\to a\to x\to a$, $a\to b\to y\to b$, and $b\to z\to b\to a\to r$, respectively.}
    \label{fig:walk-encoding}
\end{figure}
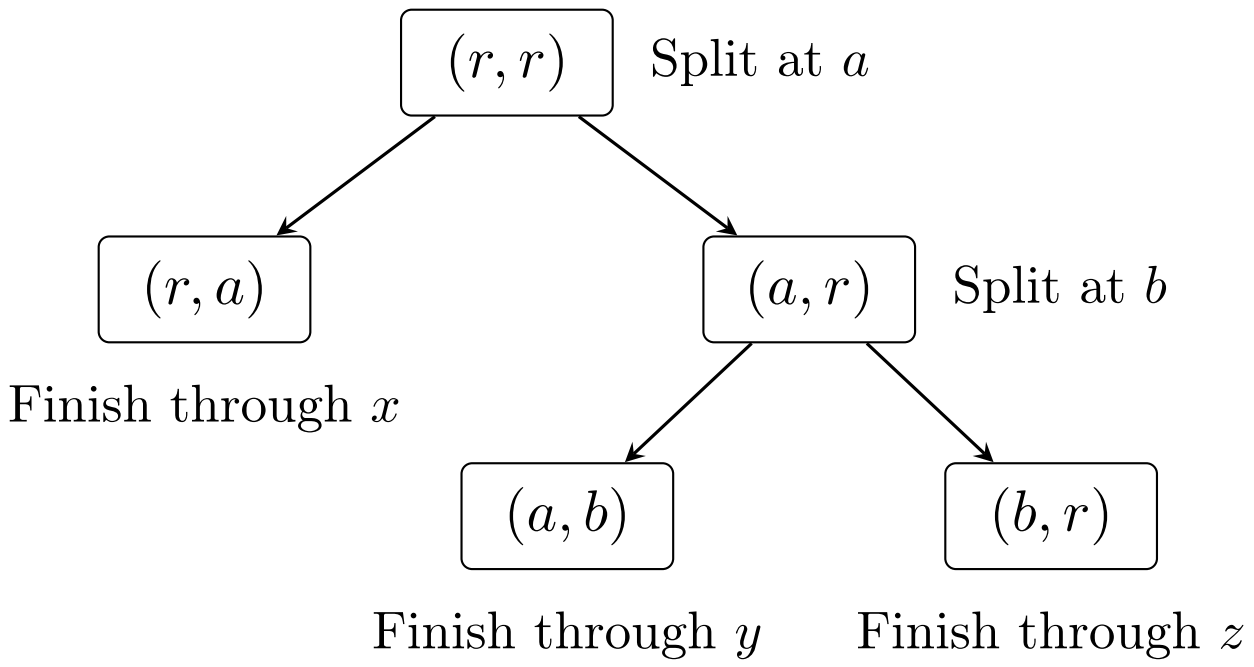

For example, consider the Euler tour in Figure~\ref{fig:euler-tour}. We first split the tour at the second occurrence of $a$, obtaining the two requests $(r,a)$ and $(a,r)$. We further split the latter at the second occurrence of $b$, obtaining the requests $(a,b)$ and $(b,r)$. The resulting three requests $(r,a)$, $(a,b)$, and $(b,r)$ can all be completed by the finish operation through $x$, $y$, and $z$, respectively. Figure~\ref{fig:walk-encoding} illustrates the corresponding recursive decomposition. Alternatively, we could obtain the same three requests in a single split by specifying $a$ and $b$ simultaneously.

\paragraph{Description complexity.}
The recursive decomposition of a walk naturally forms a tree, where each node corresponds to a request. An important observation is that, to specify a particular request in this tree, it suffices to describe the choices along the branch leading to it. In particular, when a request is split into several smaller requests, we only need to specify the two endpoints and the position of the child request that we wish to follow. The remaining splitting vertices are irrelevant to the description of this child.

A straightforward way to specify a vertex requires $\lceil\log n\rceil$ bits. Consequently, even if we recursively split a walk into two equal-sized pieces at every step, a branch of depth $\Theta(\log n)$ may require $\Theta(\log^2 n)$ bits to describe. Enumerating all possible such descriptions would therefore lead to a quasi-polynomial-size LP\footnote{This idea underlies the quasi-polynomial-time recursive greedy algorithm of Chekuri and P\'al~\cite{CP05} for Submodular Orienteering.}. Our goal is to reduce the description complexity of every branch to $O(\log n)$ bits, while allowing only a constant-factor increase in the cost of the walk and preserving all the group visits. As we will see, this allows us to represent the possible recursive decompositions in a polynomial-size graph.

\subsection{The Price of a Splitting Vertex}\label{sec:overview-prices}

Consider a request $(u,v)$ and suppose that we wish to split the walk at a vertex $w$. Recall that specifying an arbitrary vertex requires $\lceil\log n\rceil$ bits. However, since both endpoints $u$ and $v$ are already known, we may be able to describe $w$ more succinctly by exploiting its relationship with either endpoint. For instance, if $w$ is among the $2^k$ vertices closest to $u$, then, given $u$ and $k$, we can specify $w$ using only $k$ bits.

Motivated by this observation, we associate with every pair of vertices $a,w\in V$ a \emph{price} $\pi_a(w)$, which measures, up to a constant factor, the number of bits sufficient to describe $w$ given $a$. For a request $(u,v)$, we can describe a splitting vertex $w$ relative to either endpoint and thus define its price to be
\[
    \pi_{uv}(w):=\min\{\pi_u(w),\pi_v(w)\}.
\]
We emphasize that the price of a vertex measures its description complexity and is distinct from the cost of traveling to it.

\paragraph{Two properties of the price function.}
Ideally, we would like to choose splitting vertices of low price. However, inexpensive vertices may be poorly distributed along the walk. For instance, all inexpensive vertices visited by the walk may be concentrated near its two endpoints. In this case, splitting at these vertices leaves a subwalk almost as long as the original walk. Repeatedly performing such unbalanced splits may result in a large accumulated description cost along a branch of the recursive decomposition.

To overcome this difficulty, we allow small detours along the walk. Suppose that we wish to split the walk at a vertex $x$ whose price is high. If there is an inexpensive vertex $w$ close to $x$, even if $w$ does not appear on the original walk, we can insert the detour $x\to w\to x$ into the walk and split at $w$ instead. This preserves every original visit while increasing the cost of the walk by only $2d(x,w)$.

This observation motivates the following two properties of our price function. Fix a reference vertex $a$. Order the vertices by nondecreasing distance from $a$, and assign the $i$-th vertex a mass of $1/i$. Let $\mu_a(S)$ denote the total mass of a set $S\subseteq V$, and let $B(x,\rho)$ denote the ball of radius $\rho$ centered at $x$. We construct the prices so that, for every integer $k\geq h=\lceil\log\log(4n)\rceil$, the following hold.

\begin{enumerate}
    \item \textbf{Few inexpensive vertices.} There are at most $2^{O(k)}$ vertices $w$ satisfying $\pi_a(w)\leq k$.

    \item \textbf{Nearby inexpensive representatives.} For every ball $B(x,\rho)$ with $\mu_a(B(x,\rho))\geq 2^{-k}$, there exists a vertex $w$ satisfying $\pi_a(w)\leq k$ and $d(x,w)\leq 2\rho$.
\end{enumerate}

The first property controls the number of possible descriptions, while the second allows us to replace expensive splitting vertices by inexpensive representatives nearby. To obtain both properties, for each $k$, we consider the smallest ball around every vertex of mass at least $2^{-k}$ and greedily select disjoint balls in nondecreasing order of radius. The price of a vertex is the smallest $k$ for which the ball centered at that vertex is selected. The two properties follow from the disjointness of the selected balls and the order in which they are considered, respectively. We give the details in Section~\ref{sec:prices}.

\paragraph{Finding an inexpensive decomposition.}
The main technical challenge is to show that the Euler tour of an optimal solution admits a recursive decomposition for which both the accumulated description cost along every branch and the total cost of the detours are small. We briefly outline the main ideas behind this argument.

Let $b\geq 2$ be an integer parameter that controls the number of pieces into which we split a walk. We consider geometrically decreasing scales, given by powers of $b$, and associate each subwalk with an appropriate scale $R$. At scale $R$, we allow a splitting vertex to be displaced by a distance of at most $2\rho_R$, where $\rho_R=R/H^4$ and $H=2^h=\Theta(\log n)$.

A difficulty in analyzing the accumulated prices is that the endpoints of a request change throughout the recursion. Consequently, the price of the same vertex may vary from one request to another. To address this issue, we introduce a \emph{score} for each vertex $x$ at scale $R$, given by
\[
    \sigma_R(x):=
    \max\left\{
        h,
        \left\lceil
        \log\frac{|B(x,8R)|}{|B(x,\rho_R)|}
        \right\rceil
    \right\}.
\]
The second property of the price function, together with our choice of the mass distribution, guarantees that whenever $d(a,x)\leq 3R$, there exists a representative $w$ satisfying
\[
    d(x,w)\leq 2\rho_R
    \qquad\text{and}\qquad
    \pi_a(w)\leq\sigma_R(x).
\]
Crucially, the score depends only on $x$ and $R$, independently of the current request.

We now face a trade-off in choosing the splitting positions. Splitting a walk into equal-length pieces may require vertices with high scores. On the other hand, always splitting at a vertex with the minimum score may lead to a highly unbalanced recursive decomposition. To resolve this difficulty, we allow some flexibility in the choice of splitting vertices. Consider a subwalk $W=(v_0,v_1,\ldots,v_\ell)$ at scale $R$. We refer to $v_1,\ldots,v_{\ell-1}$ as the \emph{interior vertices} of $W$, where different occurrences of the same vertex are treated separately. Let $m_W$ denote the minimum score among the interior vertices of $W$. We call an interior vertex $v_i$ \emph{eligible} if $\sigma_R(v_i)\leq 2m_W$.

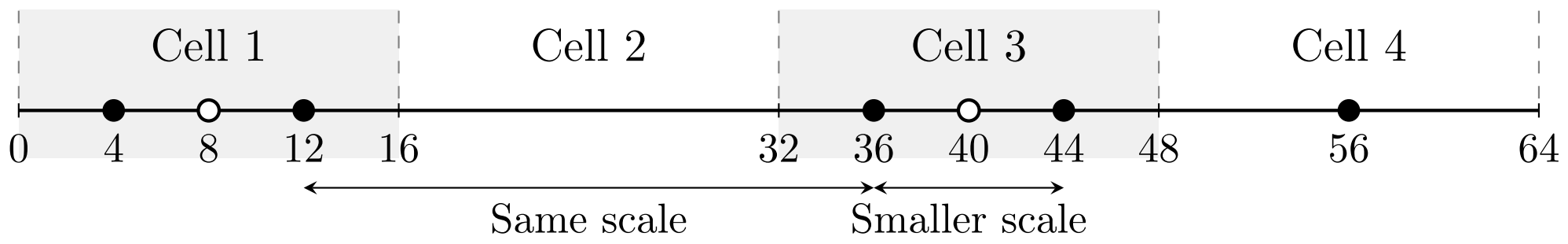
\begin{figure}[htbp]
    \centering
    \begin{tikzpicture}[x=0.2cm,y=1cm,>=stealth]

        % Cells
        \fill[gray!12] (0,-0.4) rectangle (16,0.85);
        \fill[gray!12] (32,-0.4) rectangle (48,0.85);

        \foreach \x/\i in {8/1,24/2,40/3,56/4}{
            \node at (\x,0.55) {Cell $\i$};
        }

        \foreach \x in {0,16,32,48,64}{
            \draw[dashed,gray] (\x,0.1) -- (\x,0.85);
        }

        % Time axis
        \draw[thick] (0,0) -- (64,0);

        \foreach \x in {0,4,8,12,16,32,36,40,44,48,56,64}{
            \draw (\x,0.06) -- (\x,-0.06);
            \node[below=2pt,font=\small] at (\x,0) {$\x$};
        }

        % Marked eligible vertices
        \foreach \x in {4,12,36,44,56}{
            \filldraw[black] (\x,0) circle (2.5pt);
        }

        % Unmarked eligible vertices
        \foreach \x in {8,40}{
            \draw[thick,fill=white] (\x,0) circle (2.5pt);
        }

        % Two types of progress
        \draw[<->] (12,-0.65) -- (36,-0.65);
        \node[below,font=\small] at (24,-0.65)
            {Same scale};

        \draw[<->] (36,-0.65) -- (44,-0.65);
        \node[below,font=\small] at (40,-0.65)
            {Smaller scale};

    \end{tikzpicture}
    \caption{An illustration of the marking procedure with $b=4$ and $R=64$. Filled and open circles represent marked and unmarked eligible vertices, respectively. Ineligible vertices are omitted. The unmarked eligible vertex at time $40$ lies in the interval $[36,44]$, which fits inside a single cell. In contrast, the longer interval $[12,36]$ contains no eligible interior vertex.}
    \label{fig:marking}
\end{figure}

Our goal is to ensure that every sufficiently long subwalk resulting from a split contains no eligible interior vertex. To this end, we partition the time interval of length $R$ starting at the beginning of $W$ into $b$ consecutive cells of length $R/b$ each. In every cell containing at least one eligible vertex, we mark the first and last eligible vertices along the walk. We then choose an inexpensive representative for each marked vertex and use these representatives as splitting vertices. Since each cell contributes at most two marked vertices, this procedure decomposes $W$ into at most $2b+1$ subwalks. See Figure~\ref{fig:marking} for an illustration.

The key observation is that every unmarked eligible vertex lies between two marked vertices in the same cell. Consequently, any resulting subwalk that contains an interior vertex eligible in $W$ has duration at most $R/b$ and can be assigned a smaller scale. On the other hand, if a resulting subwalk $W'$ remains at scale $R$, then every interior vertex of $W'$ must have been ineligible in $W$. Since the score of a vertex depends only on the scale and is independent of the endpoints of the request, we have $m_{W'}>2m_W$. Thus, every recursive step makes progress in one of two ways: either the scale decreases by a factor of at least $b$, or the minimum score more than doubles.

\paragraph{Bounding the accumulated description cost.}
In our construction, we recursively decompose the original Euler tour until each subwalk consists of a single step. Consider an arbitrary root-to-leaf branch of the decomposition tree, and let $(x,y)$ be the step corresponding to its leaf. Every internal node along this branch represents a subwalk containing $(x,y)$ and at least one other step. Hence, at least one of $x$ and $y$ is an interior vertex of every such subwalk.

Since the minimum score more than doubles whenever the scale remains unchanged, a geometric series argument bounds the total
description cost at scale $R$ by $O(\max\{\sigma_R(x),\sigma_R(y)\})$. Crucially, the same two vertices $x$ and $y$ suffice for all scales. A telescoping argument on the logarithmic growth of metric balls around these two vertices then bounds the total description cost along the branch by
\[
    O(\log\log n\cdot\log_b n).
\]
By choosing $b=2^{\lceil\varepsilon h\rceil}=\Theta(\log^\varepsilon n)$, this bound becomes $O(\varepsilon^{-1}\log n)$, as desired. Furthermore, our choice of $\rho_R$ ensures that the total cost of all detours is $O(\mathrm{OPT})$. We establish both bounds in Section~\ref{sec:structure}.

\subsection{From Walk Encodings to a Single Flow}
\label{sec:overview-flow}

The preceding argument establishes the existence of an $(r,r)$-walk of cost $O(\mathrm{OPT})$ that visits every group and admits an encoding of small description complexity along every branch. Of course, we do not know the optimal tour or its recursive decomposition. Our next step is to construct a single directed acyclic graph (DAG) that simultaneously represents all walk encodings satisfying the description budget.

\paragraph{The auxiliary DAG.}
For every request $(u,v)$ with a remaining description budget $K$, we recursively construct a DAG, called a \emph{block} and denoted by $\mathcal{D}(u,v,K)$, with a source labeled $u$ and a sink labeled $v$. Every source-to-sink path in this block represents a $(u,v)$-walk. The construction follows the two operations introduced in Section~\ref{sec:overview-encoding}.

\begin{enumerate}
    \item \textbf{Finish (base case).} For every vertex $z\in V$, we add a direct arc from the source to the sink of cost $d(u,z)+d(z,v)$. This arc represents the walk that travels from $u$ to $v$ through $z$ and \emph{certifies} every group containing $z$.

    \item \textbf{Split (recursive step).} If $K\geq h$, we construct $2b$ consecutive layers, each containing a copy of every vertex $w$ satisfying $\pi_{uv}(w)\leq K$. We add temporary arcs from the source to every vertex in the first layer, between every pair of vertices in consecutive layers, and from every vertex in every layer to the sink. A source-to-sink path in this layered graph specifies a sequence of at most $2b$ splitting vertices.
\end{enumerate}

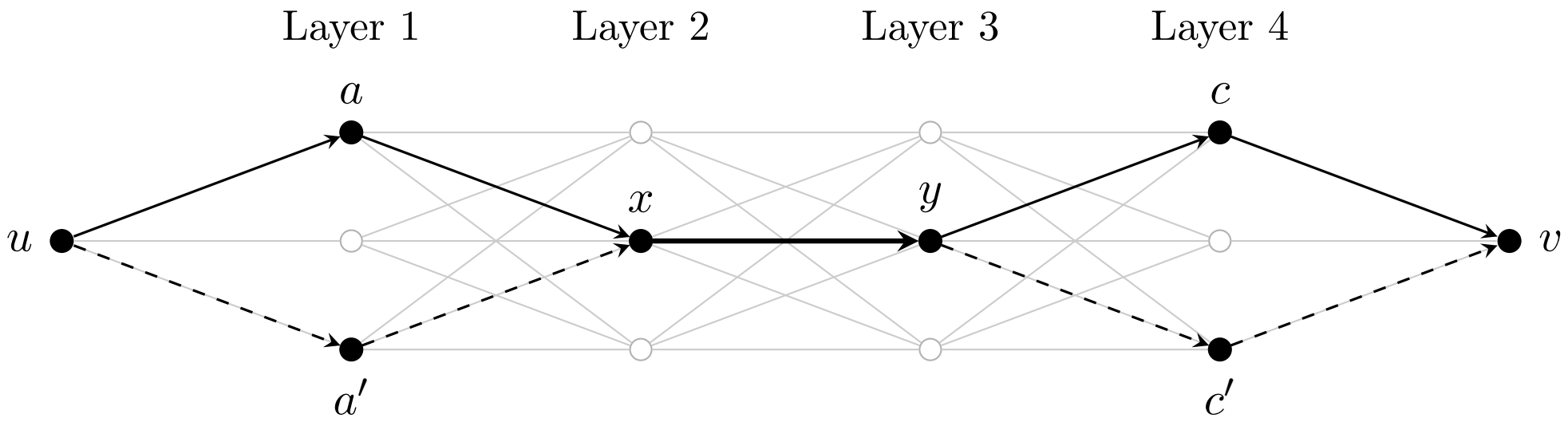
\begin{figure}[htbp]
    \centering
    \begin{tikzpicture}[
        x=2.4cm, y=0.9cm, >=stealth,
        dot/.style={circle,fill=black,inner sep=2pt}
    ]
        \node[dot,label=left:$u$] (s) at (0,0) {};
        \node[dot,label=right:$v$] (t) at (5,0) {};

        % Layer nodes
        \foreach \i in {1,...,4}{
            \node[font=\small] at (\i,1.95) {Layer $\i$};
            \foreach \j in {1,2,3}{
                \node[circle,draw=gray!60,inner sep=1.8pt]
                    (p\i\j) at (\i,2-\j) {};
            }
        }

        % Background arcs
        \foreach \j in {1,2,3}{
            \draw[gray!40,thin]
                (s) -- (p1\j) (p4\j) -- (t);
            \foreach \k in {1,2,3}{
                \draw[gray!40,thin]
                    (p1\j) -- (p2\k)
                    (p2\j) -- (p3\k)
                    (p3\j) -- (p4\k);
            }
        }

        % First path
        \foreach \i/\j in {s/p11,p11/p22,p32/p41,p41/t}{
            \draw[->,semithick] (\i) -- (\j);
        }

        % Second path
        \foreach \i/\j in {s/p13,p13/p22,p32/p43,p43/t}{
            \draw[->,semithick,dashed] (\i) -- (\j);
        }

        % Shared arc
        \draw[->,very thick] (p22) -- (p32);

        % Vertex labels
        \foreach \i/\w in {11/a,41/c,22/x,32/y}{
            \node[dot,label=above:$\w$] at (p\i) {};
        }
        \node[dot,label=below:$a'$] at (p13) {};
        \node[dot,label=below:$c'$] at (p43) {};

    \end{tikzpicture}
    \caption{Two possible splittings of a request $(u,v)$.
    The solid and dashed paths share the thick arc from $x$
    to $y$ and hence share the same block for the request
    $(x,y)$. All arcs are directed from left to right.
    Direct arcs and early exits are omitted for clarity.}
    \label{fig:overview-dag}
\end{figure}

For every temporary arc constructed in a split operation with endpoint labels $x$ and $y$, we replace it by a recursively constructed block
\[
    \mathcal{D}(x,y,K-\kappa),
    \qquad\text{where}\qquad
    \kappa=\max\{\pi_{uv}(x),\pi_{uv}(y)\}.
\]
Here, $\kappa$ is the description cost of specifying the corresponding child request, up to a constant factor. Each temporary arc is replaced by a separate block, and all paths using the same temporary arc share its corresponding block, as illustrated in Figure~\ref{fig:overview-dag}.

The crucial observation is that the description budget of a child request depends only on its two endpoints and the parent request. For instance, in Figure~\ref{fig:overview-dag}, the choices of $a$ or $a'$ and $c$ or $c'$ have no effect on the block corresponding to $(x,y)$. This allows us to bound the size of the DAG by the number of possible descriptions of individual branches of the recursive decomposition.

Let $K_0=\Theta(h\log_b n)$ be a sufficiently large initial description budget. By the first property of the price function, the number of possible child requests of description cost $k$ is at most $2^{O(k)}$. Since the accumulated description cost along every branch is at most $K_0$, the total number of blocks in $\mathcal{D}(r,r,K_0)$ is at most
\[
    2^{O(K_0)}
    =2^{O(h\log_b n)}
    =n^{O(1/\varepsilon)}.
\]
Moreover, since every recursive step incurs a description cost of at least $h$, the depth of the recursive construction is bounded by $D=O(\log_b n)$. See Section~\ref{sec:dag} for the construction and size bound.

\paragraph{The linear program and its rounding.}
We formulate a linear program that minimizes the cost of a unit source-to-sink flow in $\mathcal{D}(r,r,K_0)$. Each group distributes one unit of demand among the arcs that certify it. For every group and every block, we require that the total demand assigned to arcs within the block be at most the amount of flow entering the block. These constraints prevent repeated visits to the same group within a block from contributing excessively to its fractional coverage. Let $F$ denote the optimal value of the linear program. By the existence of the inexpensive decomposition, the DAG contains a source-to-sink path of cost $O(\mathrm{OPT})$ certifying every group. Hence, $F=O(\mathrm{OPT})$.

Consider sampling a source-to-sink path by following the flow, choosing each outgoing arc with probability proportional to the flow it carries. The expected cost of the resulting path is $F$. Using a rounding analysis in the spirit of Garg, Konjevod, and Ravi~\cite{GKR00}, we show that each group is certified with probability at least $\Omega(1/(bD))$. The analysis exploits the fact that, conditioned on the sequence of child blocks traversed by the path, the choices made inside these blocks are independent.

Consequently, if $k$ groups remain uncovered, the expected number of newly covered groups is $\Omega(k/(bD))$. Using the method of conditional expectations, we can deterministically extract a path whose cost per newly covered group is at most $O(bDF/k)$. Repeating this procedure with the same fractional solution and applying the standard harmonic charging argument for Set Cover, we obtain a collection of $(r,r)$-walks that collectively visit every group and have total cost at most
\[
    O(bDF\log q)
    =O\left(
        \frac{\log^{1+\varepsilon}n\log q}
             {\varepsilon\log\log n}
      \right)\mathrm{OPT}.
\]
Taking a spanning tree of their union completes the algorithm. See Section~\ref{sec:lp} for details.

\section{Preliminaries}\label{sec:preliminaries}

\paragraph{Notation.}
For a positive integer $k$, let $[k]:=\{1,\ldots,k\}$. We use $\log$ to denote the logarithm to base two and $\ln$ to denote the natural logarithm. In asymptotic bounds, all logarithmic factors are understood to be at least one. We denote by $d(u,v)$ the shortest-path distance between vertices $u,v\in V$. For every $x\in V$ and $\rho\geq 0$, let $B(x,\rho):=\{v\in V:d(x,v)\leq\rho\}$ be the closed ball of radius $\rho$ centered at $x$.

\paragraph{Preprocessing.}
We first contract each connected component of the subgraph formed by zero-cost edges into a single vertex, which inherits the group memberships of all vertices in that component. This preserves $\mathrm{OPT}$, since the contractions can be undone at no additional cost. We then restrict the graph and the groups to the connected component containing $r$. If any group becomes empty, the instance is infeasible. We further discard all groups containing $r$, since they are satisfied by every feasible solution. If no group remains, the single vertex $r$ is an optimal solution.

Henceforth, we may assume that $G$ is connected, all edge costs are strictly positive, and every group is nonempty and excludes $r$. In particular, $\mathrm{OPT}>0$. We retain $n$ as the number of vertices in the original instance, which is an upper bound on $|V|$ after preprocessing, and use $q$ to denote the number of remaining groups.

\paragraph{Walks in the shortest-path metric.}
A $(u,v)$-walk is a sequence of vertices $W=(v_0,v_1,\ldots,v_\ell)$ with $v_0=u$ and $v_\ell=v$. The walk consists of $\ell$ steps and has cost
\[
    c(W):=\sum_{i=1}^{\ell}d(v_{i-1},v_i).
\]
We say that $W$ visits a group $S$ if $v_i\in S$ for some $0\leq i\leq\ell$. Every such walk can be realized in $G$ at the same cost by replacing each step with a shortest path.

\begin{observation}\label{obs:walks}
There exists an $(r,r)$-walk consisting of at most $2(n-1)$ steps that visits every group and has cost at most $2\mathrm{OPT}$. Conversely, given a collection of $(r,r)$-walks that collectively visit every group, one can construct in polynomial time a feasible solution of cost at most their total cost.
\end{observation}

\begin{proof}
Doubling every edge of an optimal tree yields an Euler tour from $r$ consisting of at most $2(n-1)$ steps and having cost $2\mathrm{OPT}$ in $G$. Passing to the shortest-path metric can only decrease its cost. Conversely, realize all the walks in $G$ and take an arbitrary spanning tree of their union, which is connected since every walk contains $r$.
\end{proof}

\paragraph{Parameters.}
Throughout the paper, we set
\[
    h:=\lceil\log\log(4n)\rceil
    \qquad\text{and}\qquad
    H:=2^h.
\]
Note that $h\geq 2$ and $1+\ln n\leq\log(4n)\leq H<2\log(4n)$. We fix an integer $b$ satisfying $2\leq b\leq H$, and define
\[
    D:=64\lceil\log_b(4n)\rceil
    \qquad\text{and}\qquad
    K_0:=hD.
\]
The parameter $b$ controls the number of pieces in each recursive split, and $K_0$ is the initial description budget. Since every recursive step incurs a description cost of at least $h$, the depth of the recursive construction is at most $D$. We will frequently use the fact that $D\leq 64H$.

\section{Price Function}\label{sec:prices}

In this section, we formally construct the price function introduced in Section~\ref{sec:overview-prices} and establish its properties. The price function depends only on the shortest-path metric of the input graph and is computed once for all recursive requests.

\paragraph{The harmonic measure.}
We fix an arbitrary ordering of $V$ to break ties throughout this section. For a reference vertex $a\in V$, let $\operatorname{rank}_a(w)$ denote the position of $w$ in the ordering of vertices by nondecreasing distance from $a$, starting from one. For every subset $S\subseteq V$, we define its \emph{harmonic measure} with respect to $a$ as
\[
    \mu_a(S):=\sum_{w\in S}\frac{1}{\operatorname{rank}_a(w)}.
\]
We will use two elementary properties of the harmonic measure. First, its total measure satisfies
\[
    \mu_a(V)=\sum_{i=1}^{|V|}\frac{1}{i}
    \leq 1+\ln n\leq H.
\]
Second, if every vertex of $S$ is among the first $m$ vertices in the ordering with respect to $a$, then
\[
    \mu_a(S)\geq |S|/m.
\]

\paragraph{Construction of the price function.}
Let $k_{\max}:=\max\{h,\lceil\log n\rceil\}$. For every reference vertex $a\in V$ and every integer $k$ satisfying $h\leq k\leq k_{\max}$, we construct a set $Z_{a,k}$ of vertices by performing the following two steps.

\begin{enumerate}
    \item \textbf{Construct candidate balls.} For every $x\in V$, let
    \[
        \rho_{a,k}(x):=\min\left\{\rho\geq 0:
        \mu_a(B(x,\rho))\geq 2^{-k}\right\}.
    \]
    Let $B_{a,k}(x):=B(x,\rho_{a,k}(x))$ be the corresponding ball, which always exists since $\mu_a(V)\geq 1$.

    \item \textbf{Select disjoint balls.} Initially, set $Z_{a,k}:=\emptyset$. We process the vertices $x\in V$ in nondecreasing order of $\rho_{a,k}(x)$. We add $x$ to $Z_{a,k}$ if $B_{a,k}(x)$ is disjoint from $B_{a,k}(w)$ for every $w\in Z_{a,k}$.
\end{enumerate}

The \emph{price} of a vertex $w$ with respect to a reference vertex $a$ is the smallest integer $k$ for which $w$ is selected
as a center, namely,
\[
    \pi_a(w):=\min\{k:w\in Z_{a,k}\}.
\]
For a request $(u,v)$, we further define
\[
    \pi_{uv}(w):=\min\{\pi_u(w),\pi_v(w)\}.
\]
We next prove several properties of the price function.

\begin{lemma}[Range of prices]
\label{lem:price-range}
For arbitrary vertices $a,w\in V$, we have $h\leq\pi_a(w)\leq k_{\max}$ and $\pi_a(a)=h$. Consequently, $\pi_{uv}(u)=\pi_{uv}(v)=h$ for every $u,v\in V$.
\end{lemma}
\begin{proof}
For every $x\in V$, we have
\[
    \mu_a(\{x\})=\frac{1}{\operatorname{rank}_a(x)}
    \geq\frac{1}{n}\geq 2^{-k_{\max}}.
\]
Since distinct vertices have strictly positive distance, $B_{a,k_{\max}}(x)=\{x\}$ for every $x\in V$. These balls are pairwise disjoint, and hence $Z_{a,k_{\max}}=V$. This establishes that every price is well defined and lies between $h$ and $k_{\max}$.

Furthermore, since $\operatorname{rank}_a(a)=1$, we have $B_{a,h}(a)=\{a\}$. Every ball processed before $B_{a,h}(a)$ also has radius zero and is therefore disjoint from $\{a\}$. Thus, $a\in Z_{a,h}$ and $\pi_a(a)=h$. The final claim follows immediately from the definition of $\pi_{uv}$.
\end{proof}

\begin{lemma}[Few inexpensive vertices]\label{lem:price-count}
For every vertex $a\in V$ and integer $k\geq h$, we have
\[
    |\{w\in V:\pi_a(w)\leq k\}|<H2^{k+1}.
\]
\end{lemma}
\begin{proof}
We fix an integer $j$ with $h\leq j\leq k_{\max}$. By construction, the balls centered at the vertices in $Z_{a,j}$ are pairwise disjoint, and each has harmonic measure at least $2^{-j}$. Therefore,
\[
    |Z_{a,j}|\cdot 2^{-j}
    \leq \sum_{w\in Z_{a,j}}\mu_a(B_{a,j}(w))
    \leq \mu_a(V)\leq H.
\]
It follows that $|Z_{a,j}|\leq H2^j$. Summing over all $j\leq k$, we obtain
\[
    |\{w\in V:\pi_a(w)\leq k\}|
    \leq \sum_{j=h}^{\min\{k,k_{\max}\}}|Z_{a,j}|
    \leq H\left(\sum_{j=h}^{k}2^j\right)
    <H2^{k+1}.
\]
\end{proof}

\begin{lemma}[Nearby inexpensive representatives]\label{lem:price-representative}
Let $a,x\in V$, $\rho\geq 0$, and $k\geq h$ be an integer. If $\mu_a(B(x,\rho))\geq 2^{-k}$, then there exists a vertex
$w\in V$ satisfying
\[
    d(x,w)\leq 2\rho
    \qquad\text{and}\qquad
    \pi_a(w)\leq k.
\]
\end{lemma}

\begin{proof}
If $k>k_{\max}$, the claim follows from Lemma~\ref{lem:price-range} by taking $w=x$. Otherwise, consider the construction of $Z_{a,k}$. By the definition of $\rho_{a,k}(x)$, we have $\rho_{a,k}(x)\leq\rho$. If $x\in Z_{a,k}$, we again take $w=x$.

Suppose that $x\notin Z_{a,k}$. Then, when $x$ was processed, its candidate ball $B_{a,k}(x)$ intersected the candidate ball $B_{a,k}(w)$ of some previously selected vertex $w\in Z_{a,k}$. Since the vertices are processed in nondecreasing order of the radii of their candidate balls, we have $\rho_{a,k}(w)\leq\rho_{a,k}(x)$. By the triangle inequality,
\[
    d(x,w)
    \leq \rho_{a,k}(x)+\rho_{a,k}(w)
    \leq 2\rho_{a,k}(x)
    \leq 2\rho.
\]
Moreover, $\pi_a(w)\leq k$ since $w\in Z_{a,k}$.
\end{proof}

\begin{lemma}[Computability and scale invariance]
\label{lem:price-computation}
The price table $(\pi_a(w))_{a,w\in V}$ can be computed in polynomial time and is invariant under a common positive scaling of all edge costs.
\end{lemma}

\begin{proof}
There are at most $n$ choices of the reference vertex and $O(\log n)$ choices of $k$. For each pair $(a,k)$, the candidate balls can be computed in polynomial time by considering the pairwise distances as possible radii, and the greedy selection procedure can clearly be implemented in polynomial time. The harmonic measures can be computed exactly using $|V|!$ as a common denominator, which has polynomial bit length.

Multiplying all edge costs by a common positive factor preserves the distance orderings and hence the harmonic measures. It also scales all candidate radii by the same factor, preserving both the candidate balls as sets of vertices and their processing order. Consequently, all prices remain unchanged.
\end{proof}

\paragraph{Description complexity.}
By Lemma~\ref{lem:price-count}, given a reference vertex $a$ and an integer $k\geq h$, any vertex of price at most $k$ relative to $a$ can be specified using at most
\[
    \log(H2^{k+1})=h+k+1\leq 2k+1
\]
bits. Even if $k$ is unknown, it can be specified using $O(k)$ additional bits. Thus, the price of a vertex gives an upper bound, up to a constant factor, on the number of bits needed to describe it relative to a given reference vertex.

\section{The Auxiliary Directed Acyclic Graph}\label{sec:dag}

We now use the prices of Section~\ref{sec:prices} to encode $(r,r)$-walks as paths in a directed acyclic graph (DAG). The graph contains a path for every recursive encoding that uses at most $2b$ splitting vertices per split and incurs a total charge of at most $K_0$ along each root-to-leaf branch.

\subsection{Recursive Construction}\label{sec:dag-construction}

We use \emph{vertices} and \emph{edges} for the input graph $G$ and \emph{nodes} and \emph{arcs} for the auxiliary graph. Each node $\xi$ has a label $\lambda(\xi)\in V$. For a request $(u,v)$ with remaining description budget $K\in\mathbb{Z}_{\geq 0}$, we construct a \emph{block} $B=\mathcal{D}(u,v,K)$. Its source $s_B$ and sink $t_B$ are distinct nodes labeled $u$ and $v$, respectively\footnote{They might have the same label in the input graph $G$.}. The two operations of Section~\ref{sec:overview-encoding} give rise to the following construction.

\begin{enumerate}
    \item \textbf{Finish (base case).} For each $z\in V$, we add a direct arc $e_{B,z}$ from $s_B$ to $t_B$ representing the walk $(u,z,v)$. Its cost and the set of groups it \emph{certifies} are
    \[
        C_{e_{B,z}}:=d(u,z)+d(z,v),
        \qquad
        L_{e_{B,z}}:=\{i\in[q]:z\in S_i\}.
    \]
    These parallel arcs are distinct. Only groups containing $z$ are certified, even if the shortest paths visit other groups. All direct arcs are available even when $K=0$.

    \item \textbf{Split (recursive step).} If $K<h$, the construction of $B$ is complete. Otherwise, we create $2b$ consecutive layers, each containing one node labeled $w$ for every vertex in
    \[
        V_{uv}(K):=\{w\in V:\pi_{uv}(w)\leq K\}.
    \]
    We add temporary arcs from $s_B$ to all first-layer nodes, from every node in layer $i$ to every node in layer $i+1$ for $i\in[2b-1]$, and from every layer node to $t_B$. We call this layered graph of temporary arcs the \emph{skeleton} of $B$.
\end{enumerate}

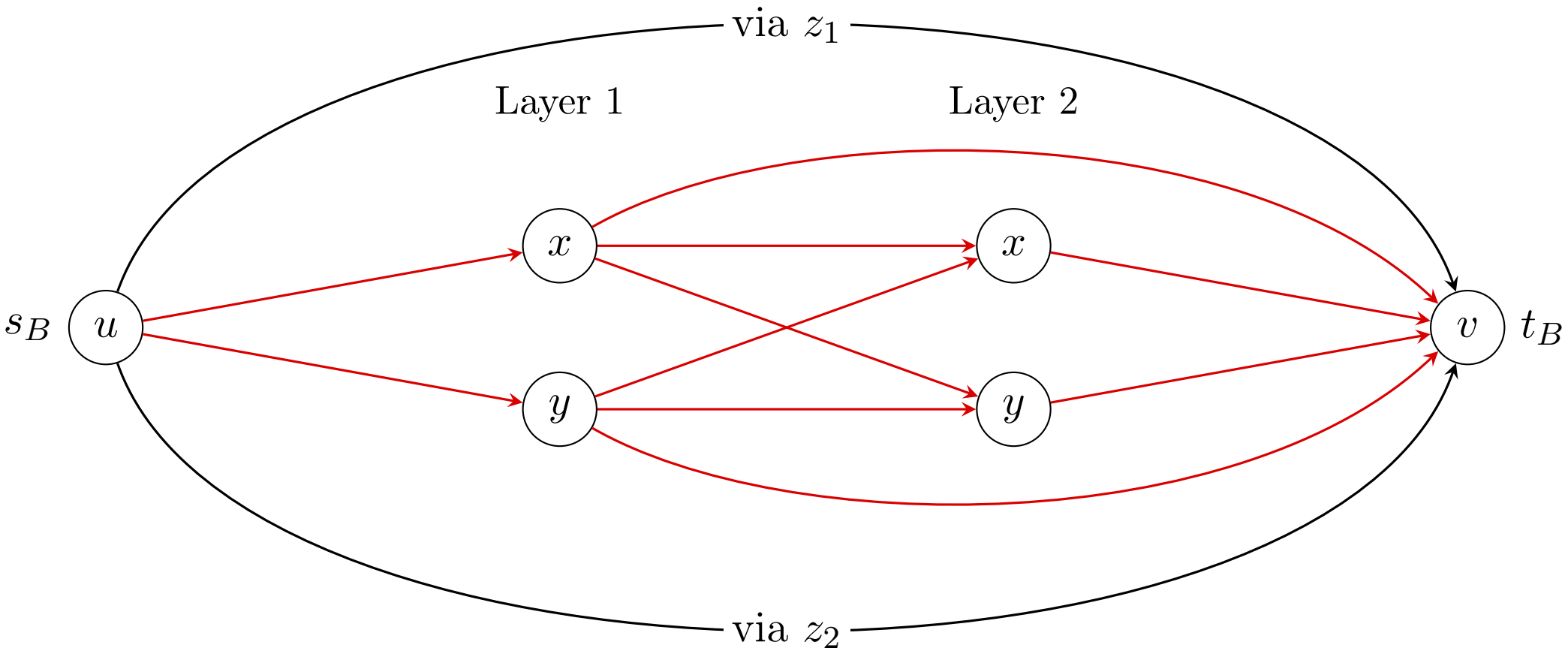
\begin{figure}[!htbp]
    \centering
    \begin{tikzpicture}[
        >=stealth,
        vertex/.style={
            circle,draw,fill=white,
            minimum size=6.5mm,inner sep=1pt
        },
        direct/.style={->,semithick},
        temporary/.style={->,semithick,red!85!black},
        via/.style={fill=white,inner sep=2pt}
    ]
        % Source and sink
        \node[vertex,label=left:$s_B$] (s) at (0,0) {$u$};
        \node[vertex,label=right:$t_B$] (t) at (12,0) {$v$};

        % Two candidates in each layer
        \foreach \i in {1,2}{
            \node[vertex] (x\i) at (4*\i,0.72) {$x$};
            \node[vertex] (y\i) at (4*\i,-0.72) {$y$};
            \node[font=\small] at (4*\i,1.97) {Layer $\i$};
        }

        % Direct arcs
        \draw[direct] (s.72)
            .. controls (1.2,3.45) and (10.8,3.45)
            .. node[via] {via $z_1$} (t.108);
        \draw[direct] (s.-72)
            .. controls (1.2,-3.45) and (10.8,-3.45)
            .. node[via] {via $z_2$} (t.-108);

        % Temporary arcs
        \foreach \i in {x,y}{
            \draw[temporary] (s) -- (\i1);
            \foreach \j in {x,y}{
                \draw[temporary] (\i1) -- (\j2);
            }
            \draw[temporary] (\i2) -- (t);
        }

        % Early exits from the first layer
        \draw[temporary] (x1.30)
            .. controls (6,1.87) and (10,1.87)
            .. (t.141);
        \draw[temporary] (y1.-30)
            .. controls (6,-1.87) and (10,-1.87)
            .. (t.-141);
    \end{tikzpicture}
    \caption{A block before expansion, with $b=1$ for illustration. We show two nodes per layer and two direct arcs (black). Each temporary arc (red) will be expanded into a separate child block.}
    \label{fig:block-construction}
\end{figure}

A skeleton path that exits after layer $k$ selects $k$ splitting vertices $w_1,\ldots,w_k$ in order. Its $k+1$ arcs represent the requests $(w_{i-1},w_i)$ for $i\in[k+1]$, where $w_0=u$ and $w_{k+1}=v$. We present an example in Figure~\ref{fig:block-construction}.

\paragraph{Expanding the skeleton.}
Consider a temporary arc $\alpha=(\xi,\xi')$ with endpoint labels $x=\lambda(\xi)$ and $y=\lambda(\xi')$. Its \emph{charge} is
\begin{equation}
    \kappa_{uv}(x,y):=\max\{\pi_{uv}(x),\pi_{uv}(y)\}.
    \label{eq:charge}
\end{equation}
Both prices are evaluated relative to the parent request $(u,v)$. Their maximum bounds the sum of the two prices within a factor of two. Since $\pi_{uv}(u)=\pi_{uv}(v)=h$ by Lemma~\ref{lem:price-range}, every temporary arc has charge between $h$ and $K$.

Next, we replace $\alpha$ by a fresh copy of block $\mathcal{D}(x,y,K-\kappa_{uv}(x,y))$, identifying its source with $\xi$ and its sink with $\xi'$. The budget of this child is independent of the other pieces of the split. All paths using $\alpha$ share this child block (see Figure~\ref{fig:overview-dag}). Distinct temporary arcs receive separate blocks with disjoint interiors, even if their requests and budgets coincide.

The root block $B_0=\mathcal{D}(r,r,K_0)$ defines the full graph $\mathcal{D}=(W,A)$ with source $s$ and sink $t$. Each recursive call decreases the budget by at least $h$, so the recursion has depth at most $K_0/h=D$. Only direct arcs remain in $A$.

\subsection{Blocks, Paths, and Walks}\label{sec:dag-structure}

\begin{figure}[htbp]
    \centering
    \begin{tikzpicture}[
        >=stealth,
        block/.style={
            draw=black!75, rounded corners=2pt
        },
        terminal/.style={
            circle, draw, fill=white,
            minimum size=5.5mm, inner sep=0pt
        }
    ]
        % Root block
        \draw[block,fill=black!10]
            (-1,-1.5) rectangle (14.2,2.8);
        \node at (6.6,2.4) {$\mathcal{D}(r,r,K_0)$};

        % Split at a
        \draw[block,fill=white]
            (-0.6,-1.1) rectangle (4.4,2);
        \draw[block,fill=black!5]
            (4.4,-1.1) rectangle (13.8,2);
        \node at (2,1.6) {$\mathcal{D}(r,a,K_1)$};
        \node at (9.1,1.6) {$\mathcal{D}(a,r,K_1)$};

        % Split the second child at b
        \draw[block,fill=white]
            (4.4,-0.65) rectangle (8.8,1.2);
        \draw[block,fill=white]
            (8.8,-0.65) rectangle (13.5,1.2);
        \node at (6.6,0.83) {$\mathcal{D}(a,b,K_2)$};
        \node at (11.15,0.83) {$\mathcal{D}(b,r,K_2)$};

        % The selected path
        \foreach \i/\x/\w in {0/0/r,1/4.4/a,2/8.8/b,3/13/r}{
            \node[terminal] (v\i) at (\x,0) {$\w$};
        }
        \foreach \i/\j/\w in {0/1/x,1/2/y,2/3/z}{
            \draw[->,thick] (v\i) --
                node[above] {via $\w$} (v\j);
        }
    \end{tikzpicture}
    \caption{The encoding of Figure~\ref{fig:walk-encoding} as a path in $\mathcal{D}$. The nested rectangles show the recursive blocks traversed by the path. The split at $a$ gives both children budget $K_1=K_0-\pi_r(a)$, and the split at $b$ gives both grandchildren budget $K_2=K_1-\pi_{ar}(b)$. The three direct arcs correspond to finishing through $x$, $y$, and $z$, in that order. A direct arc of $B_0$ would also start at $s$ but would bypass the block $\mathcal{D}(r,a,K_1)$.}
\label{fig:nested-blocks}
\end{figure}
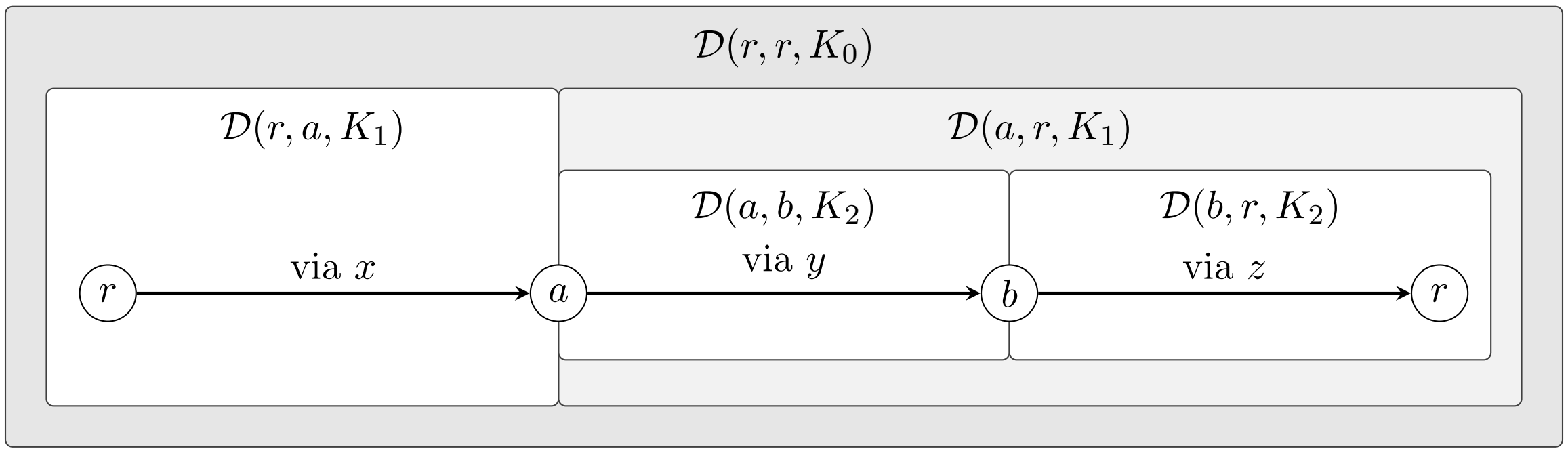

The recursive calls form a rooted tree of blocks. For each block $B$, let $A(B)$ consist of all direct arcs introduced by $B$ or its descendants. A path \emph{enters} $B$ if it uses an arc of $A(B)$. Several blocks may share a source, so visiting $s_B$ alone does not imply that the path enters $B$ (see Figure~\ref{fig:nested-blocks}).

We also regard each direct arc $e$ as a \emph{singleton block} with $A(e)=\{e\}$ and its tail and head as source and sink. Let $\mathcal{B}$ denote the family of all blocks. The children $\operatorname{ch}(B)$ of a recursive block $B$ are its own direct arcs, viewed as singleton blocks, and the blocks replacing its temporary arcs. Their arc sets partition $A(B)$, so
\begin{equation}
    A(B)=\biguplus_{B'\in\operatorname{ch}(B)} A(B').
    \label{eq:block-partition}
\end{equation}
A singleton has height zero. The height of a recursive block is one plus the maximum height of its children. In particular, $\operatorname{ht}(B_0)\leq D+1$.

\begin{lemma}[Block traversal]\label{lem:block-traversal}
The graph $\mathcal{D}$ is acyclic. If an $s$--$t$ path $P$ enters a block $B$, the arcs of $P$ in $A(B)$ form a single contiguous subpath from $s_B$ to $t_B$. For a recursive block $B$, this subpath traverses at most $2b+1$ children of $B$.
\end{lemma}
\begin{proof}
Each block admits a topological ordering with its source first and its sink last. This is immediate for a block consisting only of direct arcs. Otherwise, order the skeleton by layer, with $s_B$ first and $t_B$ last. Immediately after each node, insert the interior nodes of the children starting there. Order these children arbitrarily and use the inductive ordering within each child. The interiors are disjoint and precede their respective sinks, so every arc points forward.

Every interior node of $B$ is incident only to arcs of $A(B)$. Within $B$, no arc enters $s_B$ or leaves $t_B$. Hence, $P$ enters $B$ at $s_B$ and stays in $B$ until it reaches $t_B$. Acyclicity precludes reentry. For a recursive block, contracting each child traversal to an arc gives a \emph{local path} consisting of a single direct arc or a skeleton path of at most $2b+1$ arcs.
\end{proof}

For a path $P$, let $C(P):=\sum_{e\in P}C_e$. We say that $P$ \emph{certifies} $S_i$ if $i\in L_e$ for some $e\in P$.

\begin{lemma}[From paths to walks]\label{lem:path-to-walk}
Every $s$--$t$ path $P$ in $\mathcal{D}$ represents an $(r,r)$-walk of cost $C(P)$ that visits every group certified by $P$.
\end{lemma}
\begin{proof}
We replace each direct arc $e_{B,z}$ of $P$ by the walk $(\lambda(s_B),z,\lambda(t_B))$. Consecutive arcs share a node, so these walks concatenate at matching endpoints. Since $\lambda(s)=\lambda(t)=r$, the resulting walk starts and ends at $r$. Each replacement preserves the cost of the arc and visits a member of every group it certifies.
\end{proof}

For the converse, consider the decomposition tree of a walk. An edge from a request $(u,v)$ to a child $(x,y)$ has charge $\kappa_{uv}(x,y)$ as in equality~\eqref{eq:charge}. The charge of a branch is the sum of its edge charges.

\begin{lemma}[From encodings to paths]\label{lem:encoding-to-path}
Suppose a recursive encoding of an $(r,r)$-walk uses at most $2b$ splitting vertices per split and every root-to-leaf branch has charge at most $K_0$. Then $\mathcal{D}$ contains an $s$--$t$ path realizing the encoding, with one direct arc for each finish operation in left-to-right order.
\end{lemma}
\begin{proof}
We map the root request to $B_0$. Inductively, suppose a request $(u,v)$ is mapped to $B=\mathcal{D}(u,v,K)$, where $K$ is $K_0$ less the charge accumulated on the way to this request. If it finishes through $z$, take the direct arc $e_{B,z}$.

Otherwise, let $w_1,\ldots,w_k$ be the splitting vertices, with $w_0=u$ and $w_{k+1}=v$. Each child lies on a branch extending to a leaf. Since all charges are nonnegative, $\kappa_{uv}(w_{i-1},w_i)\leq K$ for every $i\in[k+1]$. Hence, $K\geq h$ and each splitting vertex belongs to $V_{uv}(K)$. As $k\leq2b$, we may select $w_i$ in layer $i$ for each $i\in[k]$ and then exit to $t_B$. The $i$-th arc of this skeleton path expands to a child block with budget $K-\kappa_{uv}(w_{i-1},w_i)$, preserving the invariant. Concatenating the recursively obtained child paths in order gives the desired path.
\end{proof}

\subsection{Size of the Auxiliary Graph}\label{sec:dag-size}

A path in the DAG traverses all the pieces of a chosen split. To identify a single block, it suffices to specify one child at each level on the branch of recursive calls leading to it.

\begin{lemma}[Size of the auxiliary graph]\label{lem:dag-size}
The graph $\mathcal{D}=(W,A)$ satisfies $|W|+|A|\leq 2^{O(K_0)}$. It can be constructed, together with the sets $A(B)$ for all $B\in\mathcal{B}$, in time
\[
    2^{O(K_0)}\operatorname{poly}(n,q)
    = n^{O(\log\log n/\log b)}\operatorname{poly}(q).
\]
\end{lemma}
\begin{proof}
Fix a block $\mathcal{D}(u,v,K)$. For a temporary arc of charge $k$, both endpoint labels lie in $V_{uv}(k)$, which has size less than $2H\,2^{k+1}$ by Lemma~\ref{lem:price-count} applied to $u$ and $v$. There are $1+(2b-1)+2b=4b$ possible layer transitions, including all entrances and exits. The transition and the two labels determine the arc. Hence, there are at most
\[
    4b\bigl(2H\,2^{k+1}\bigr)^2=2^{O(k)}
\]
recursive children of charge $k$, since $b\leq H=2^h\leq 2^k$.

Fix a sequence of charges $k_1,\ldots,k_j$ along a branch of recursive calls. The number of blocks reached by this sequence is at most
\[
    \prod_{i=1}^j 2^{O(k_i)}
    =2^{O(k_1+\cdots+k_j)}
    \leq 2^{O(K_0)}.
\]
Since the charges are positive integers, the sequence is uniquely determined by its set of partial sums, a subset of $[K_0]$. Thus, there are at most $2^{K_0}$ sequences and $2^{O(K_0)}$ recursive blocks in total.

Each recursive block creates at most $2bn$ layer nodes and $n$ direct arcs. Since $\log b\leq h$, we have $K_0=hD\geq64\log(4n)$, so these factors are absorbed in $2^{O(K_0)}$. Each direct arc is recorded in its singleton block, the block introducing it, and at most $D$ ancestors. The work per recursive block is polynomial in $n$ and $q$. The running-time bound follows from $K_0=O(\log\log n\cdot\log_b n)$.
\end{proof}

In particular, choosing $b=2^{\lceil\varepsilon h\rceil}$ gives $\log b\geq\varepsilon h$, so the construction takes time $n^{O(1/\varepsilon)}\operatorname{poly}(q)$.

\section{A Low-Cost Certifying Path}\label{sec:structure}

In this section, we prove the main structural result of the paper.

\begin{lemma}[A low-cost certifying path]\label{lem:certifying-path}
The auxiliary graph $\mathcal{D}$ contains an $s$--$t$ path $P$ that certifies every group and satisfies $C(P)=O(\mathrm{OPT})$.
\end{lemma}

We start with an Euler tour of a doubled optimal tree and allow small detours to inexpensive splitting vertices. We will use at most $2b$ splitting vertices per split and bound the total \emph{charge} along each root-to-leaf branch by $K_0$. Lemma~\ref{lem:encoding-to-path} then guarantees that the resulting encoding appears in $\mathcal{D}$. To bound the \emph{cost} of the corresponding path, we must account for the detours over the entire decomposition.

\subsection{Encoding the Optimal Tour}\label{sec:encoding-opt}

Let $W^*=(z_0,z_1,\ldots,z_m)$ be the Euler tour obtained by doubling the edges of an optimal tree, viewed in the shortest-path metric. Thus, $z_0=z_m=r$, $m\leq 2(n-1)$, and $c(W^*)\leq 2\mathrm{OPT}$. We distinguish different occurrences of the same vertex by their indices.

An interval $I=[i,j]$, where $0\leq i<j\leq m$, represents the subwalk $(z_i,\ldots,z_j)$. Starting with $[0,m]$, we recursively split each interval of at least two steps at one or more interior indices. If the selected indices are $i_1<\cdots<i_k$, the children of $I$ are
\[
    [i_0,i_1],\ [i_1,i_2],\ \ldots,\ [i_k,i_{k+1}],
    \qquad i_0=i,\quad i_{k+1}=j.
\]
The leaves of this decomposition are the individual steps of $W^*$.

When we split at an index $\ell$, we choose a \emph{representative} $w_\ell$ for $z_\ell$ and use it as the common endpoint of the two adjacent requests. Each interior index $\ell$ is selected exactly once, at the unique split that separates the steps $[\ell-1,\ell]$ and $[\ell,\ell+1]$. All descendants that retain this endpoint inherit the same representative. We set $w_0=w_m=r$.

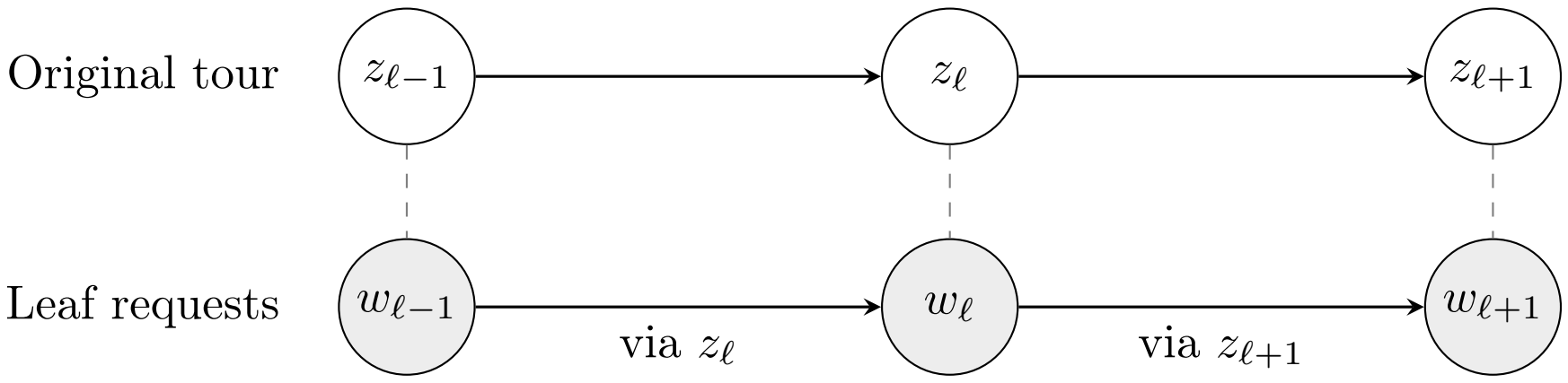
\begin{figure}[htbp]
    \centering
    \begin{tikzpicture}[
        >=stealth,
        vertex/.style={
            circle,draw,minimum size=10mm,inner sep=1pt
        },
        every node/.style={font=\small}
    ]
        \node[anchor=east] at (-0.8,1.7) {Original tour};
        \node[anchor=east] at (-0.8,0) {Leaf requests};

        \foreach \p/\x/\idx in {
            a/0/{\ell-1},b/4/{\ell},c/8/{\ell+1}
        }{
            \node[vertex] (z\p) at (\x,1.7) {$z_{\idx}$};
            \node[vertex,fill=black!7] (w\p) at (\x,0)
                {$w_{\idx}$};
            \draw[dashed,gray] (z\p) -- (w\p);
        }

        \draw[->,semithick] (za) -- (zb);
        \draw[->,semithick] (zb) -- (zc);
        \draw[->,semithick] (wa) --
            node[below] {via $z_\ell$} (wb);
        \draw[->,semithick] (wb) --
            node[below] {via $z_{\ell+1}$} (wc);
    \end{tikzpicture}
    \caption{Two consecutive steps of the tour and their leaf requests. Dashed lines pair each original vertex with its representative. The first request visits $z_\ell$ before reaching $w_\ell$.}
    \label{fig:tour-representatives}
\end{figure}

The request associated with $I=[i,j]$ is $(w_i,w_j)$. If $I$ is split at $i_1,\ldots,i_k$, we split its request at $w_{i_1},\ldots,w_{i_k}$ in order. By equality~\eqref{eq:charge}, the charge of a child $[i',j']$ is $\kappa_{w_iw_j}(w_{i'},w_{j'})$. At a leaf $[\ell-1,\ell]$, we finish $(w_{\ell-1},w_\ell)$ through the \emph{original} vertex $z_\ell$, as illustrated in Figure~\ref{fig:tour-representatives}. This choice ensures that every group containing $z_\ell$ is certified, even when $w_\ell\neq z_\ell$.

\begin{lemma}[Cost of an encoding]\label{lem:encoding-cost}
Suppose each split selects at most $2b$ interior indices and each root-to-leaf branch has charge at most $K_0$. Then, $\mathcal{D}$ contains an $s$--$t$ path $P$ certifying every group such that
\begin{equation}
    C(P)\leq c(W^*)+2\sum_{\ell=1}^{m-1}d(z_\ell,w_\ell).
    \label{eq:encoding-cost}
\end{equation}
\end{lemma}
\begin{proof}
By Lemma~\ref{lem:encoding-to-path}, the encoding gives an $s$--$t$ path with one direct arc for each leaf. These arcs finish through $z_1,\ldots,z_m$ in order. Since $z_m=z_0$ and $W^*$ visits every group, the path certifies every group. The arc for $[\ell-1,\ell]$ has cost
\[
    d(w_{\ell-1},z_\ell)+d(z_\ell,w_\ell)
    \leq d(w_{\ell-1},z_{\ell-1})+d(z_{\ell-1},z_\ell)
        +d(z_\ell,w_\ell).
\]
Summing over $\ell\in[m]$ counts each interior displacement twice, once for each adjacent step. The displacements at $0$ and $m$ are zero.
\end{proof}

\subsection{Scales and Scores}\label{sec:scales}

By the scale invariance of prices established in Section~\ref{sec:prices}, multiplying all edge costs by a common positive factor preserves the structure of $\mathcal{D}$ and scales all arc costs by the same factor. We may therefore assume that $\mathrm{OPT}=n$ for the remainder of the proof throughout this section.

\paragraph{Times and scales.} We assign each step a duration equal to one plus its length. Let $\tau_0:=0$ and
\[
    \tau_\ell:=\tau_{\ell-1}+1+d(z_{\ell-1},z_\ell)
    \qquad (\ell\in[m]).
\]
Write $|I|:=\tau_j-\tau_i$ for the duration of $I=[i,j]$. The extra unit ensures that $|I|$ bounds the number of steps even when their lengths are arbitrarily small. We have
\[
    |I|\geq j-i,\qquad d(z_i,z_j)\leq |I|,\qquad
    \tau_m=m+c(W^*)<4n.
\]
We use the set of scales
\[
    \mathcal R:=\left\{b,b^2,\ldots,b^{\lceil\log_b(4n)\rceil}\right\},
    \qquad \rho_R:=R/H^4\quad \text{for every } R\in\mathcal R.
\]
Thus, $|\mathcal R|=D/64\leq H$. At scale $R$, we allow a displacement of at most $2\rho_R$.

\paragraph{Scores.} The price of a splitting vertex depends on the endpoints of the current request. To compare successive splits, we need a bound that remains valid when these endpoints change. For $x\in V$ and $R\in\mathcal R$, we define
\[
    \gamma_R(x):=\log\frac{|B(x,8R)|}{|B(x,\rho_R)|},
    \qquad
    \sigma_R(x):=\max\{h,\lceil\gamma_R(x)\rceil\}.
\]
We call $\sigma_R(x)$ the \emph{score} of $x$ at scale $R$. The next lemma shows that the same score bounds the price of a nearby representative for every reference vertex within distance $3R$ of $x$. The representative itself may depend on the reference vertex.

\begin{lemma}[Inexpensive representatives]\label{lem:score-representative}
Let $R\in\mathcal R$ and $a,x\in V$ satisfy $d(a,x)\leq 3R$. There exists $w\in V$ such that
\[
    d(x,w)\leq 2\rho_R
    \qquad\text{and}\qquad
    \pi_a(w)\leq\sigma_R(x).
\]
\end{lemma}
\begin{proof}
Every $z\in B(x,\rho_R)$ satisfies $d(a,z)\leq 4R$. Thus, $z$ and all vertices preceding it in the ordering from $a$ belong
to $B(a,4R)\subseteq B(x,8R)$. In particular, $\operatorname{rank}_a(z)\leq |B(x,8R)|$. Summing over $z\in B(x,\rho_R)$ gives
\[
    \mu_a(B(x,\rho_R))
    \geq \frac{|B(x,\rho_R)|}{|B(x,8R)|}
    =2^{-\gamma_R(x)}
    \geq 2^{-\sigma_R(x)}.
\]
Lemma~\ref{lem:price-representative} now applies with $k=\sigma_R(x)$ and $\rho=\rho_R$.
\end{proof}

\begin{lemma}[Telescoping over scales]\label{lem:scale-sum}
For every $x\in V$, we have $\sum_{R\in\mathcal R}\gamma_R(x)\leq 7h|\mathcal R|$.
\end{lemma}
\begin{proof}
Fix $x\in V$ and let $f(t):=\log|B(x,t)|$ for $t\geq 0$. At each scale $R$, the quantity $\gamma_R(x)=f(8R)-f(\rho_R)$ measures the increase of $f$ over the interval $[\rho_R,8R]$. Since $f$ is nondecreasing and takes values in $[0,\log n]$, its total increase is at most $\log n$.

Consider scales $R_1<\cdots<R_\ell$ whose corresponding intervals have pairwise disjoint interiors. Then, $8R_i\leq\rho_{R_{i+1}}$ for every $1\leq i<\ell$. By monotonicity, $f(8R_i)\leq f(\rho_{R_{i+1}})$, which implies that
\[
    \sum_{i=1}^{\ell}\gamma_{R_i}(x)
    =\sum_{i=1}^{\ell}\bigl(f(8R_i)-f(\rho_{R_i})\bigr)
    \leq f(8R_\ell)-f(\rho_{R_1})
    \leq\log n.
\]

The intervals for consecutive scales in $\mathcal R$ may overlap. To apply the preceding bound, observe that for $R<R'$, the condition $8R\leq\rho_{R'}=R'/H^4$ is equivalent to $R'/R\geq 8H^4$. We therefore set $p:=\lceil\log_b(8H^4)\rceil$ and partition the scales $b^k$ according to the residue of $k$ modulo $p$. Within each class, consecutive scales differ by a factor of $b^p\geq 8H^4$. Thus, each class contributes at most $\log n$ to the sum.

Finally, $H=2^h$, $\log b\leq h$, and $h\geq 2$ imply that $p\leq (3+4h)/\log b+1\leq 7h/\log b$. Summing over all residue classes gives
\[
    \sum_{R\in\mathcal R}\gamma_R(x)
    \leq p\log n
    \leq 7h\log_b n
    \leq 7h|\mathcal R|.
    \qedhere
\]
\end{proof}

\subsection{The Recursive Decomposition}\label{sec:decomposition}

We now specify where to split each interval and how to choose the representatives. The decomposition is used only in the proof. Throughout the construction, times and scores refer to the original tour $W^*$. We first construct the entire decomposition and then verify the description budget.

\paragraph{Choosing a reference endpoint.} Consider an interval $I=[i,j]$ with request $(w_i,w_j)$. To apply Lemma~\ref{lem:score-representative}, we need a reference endpoint close to the interior vertices of $I$. One of $w_i,w_j$ may have been chosen several splits earlier, at a much larger scale. A single nearby endpoint suffices, however, since $\pi_{w_iw_j}$ takes the minimum of the two prices.

If the parent of $I$ was split at scale $R$, let $\widehat{\rho}_I:=\rho_R$ be the \emph{inherited radius} of $I$. We set $\widehat{\rho}_{[0,m]}=0$. We maintain the invariant
\begin{equation}
    \min\{d(w_i,z_i),d(w_j,z_j)\}\leq 2\widehat{\rho}_I.
    \label{eq:reference-invariant}
\end{equation}
It holds at the root since $w_0=z_0=w_m=z_m=r$.

\paragraph{Splitting an interval.} If $j=i+1$, we finish through $z_j$. Otherwise, we choose $p\in\{i,j\}$ with $d(w_p,z_p)\leq 2\widehat{\rho}_I$ and use $a=w_p$ as the reference vertex for this split.

\begin{enumerate}
    \item \textbf{Choose the scale.} Let $R_I$ be the smallest scale in $\mathcal R$ satisfying
    \begin{equation}
        R_I\geq\max\{|I|,\widehat{\rho}_I\}.
        \label{eq:interval-scale}
    \end{equation}
    We write $R=R_I$ for the rest of the split.

    \item \textbf{Identify eligible vertices.} Let $m_I:=\min_{i<\ell<j}\sigma_R(z_\ell)$. An interior vertex $z_\ell$ is \emph{eligible} in $I$ if $\sigma_R(z_\ell)\leq 2m_I$.

    \item \textbf{Mark splitting positions.} We partition $[\tau_i,\tau_i+R)$ into $b$ consecutive half-open cells of length $R/b$. In each cell containing eligible vertices, we mark the first and last such vertices, counting a single eligible vertex only once (see Figure~\ref{fig:marking}). Let $i_1<\cdots<i_k$ be the marked indices.

    \item \textbf{Choose representatives.} For every marked index $\ell$, we use Lemma~\ref{lem:score-representative} to choose $w_\ell$ satisfying
    \[
        d(z_\ell,w_\ell)\leq 2\rho_R
        \qquad\text{and}\qquad
        \pi_a(w_\ell)\leq\sigma_R(z_\ell).
    \]

    \item \textbf{Recurse.} Set $i_0=i$ and $i_{k+1}=j$. For each $t\in[k+1]$, we recurse on $[i_{t-1},i_t]$ with request $(w_{i_{t-1}},w_{i_t})$ and inherited radius $\rho_R$.
\end{enumerate}

\begin{lemma}[Properties of the decomposition]\label{lem:decomposition-properties}
The construction is well defined and terminates at individual steps of $W^*$. Each split of an interval $I$ selects between one and $2b$ indices. Every child satisfies inequality~\eqref{eq:reference-invariant} and has charge at most $2m_I$.
\end{lemma}
\begin{proof}
Suppose $I$ satisfies inequality~\eqref{eq:reference-invariant} and has at least two steps. At the root, a scale exists since $\tau_m<4n$. For any nonroot interval, its parent's scale bounds both its duration and its inherited radius. Thus, a scale always exists and scales never increase along a branch.

Every interior vertex $z_\ell$ lies within distance $|I|$ of $z_p$. By the triangle inequality,
\[
    d(a,z_\ell)\leq d(w_p,z_p)+d(z_p,z_\ell)
    \leq 2\widehat{\rho}_I+|I|\leq 3R_I.
\]
This is why inquality~\eqref{eq:interval-scale} accounts for the inherited radius. Lemma~\ref{lem:score-representative} therefore applies to every marked vertex.

All interior times lie in $[\tau_i,\tau_i+R_I)$, and a vertex attaining the minimum score is eligible. Hence, at least one index is marked, and each of the $b$ cells contributes at most two. Every child has at least one newly marked endpoint, whose displacement is at most $2\rho_{R_I}$. This proves the invariant for every child. Each child has strictly fewer steps than $I$, so the recursion terminates at individual steps.

Finally, a newly chosen representative satisfies
\[
    \pi_{w_iw_j}(w_\ell)\leq\pi_a(w_\ell)
    \leq\sigma_{R_I}(z_\ell)\leq 2m_I.
\]
The two inherited endpoints $w_i,w_j$ have price $h\leq m_I$ relative to $(w_i,w_j)$ by Lemma~\ref{lem:price-range}. Taking the maximum of the two endpoint prices as in equality~\eqref{eq:charge} proves the charge bound.
\end{proof}

The reason for marking both the first and the last eligible vertex in each cell is that any eligible vertex left unmarked is confined between two marks in the same cell. This gives the following progress guarantee.

\begin{lemma}[Progress]\label{lem:split-progress}
Let $J$ be a nonleaf child of $I$. Then, either
\[
    R_J\leq R_I/b,
    \qquad\text{or}\qquad
    R_J=R_I\ \text{ and }\ m_J>2m_I.
\]
\end{lemma}
\begin{proof}
We write $R=R_I$. Suppose some interior vertex of $J$ was eligible in $I$. Its index was not marked, so it lies strictly between the first and last marked indices of its cell. The endpoints of $J$ are consecutive in the list $i_0,\ldots,i_{k+1}$, so $J$ lies entirely between these two marks. Thus, $|J|<R/b$. As $J$ has at least two steps, $R/b>|J|\geq 2$, so $R/b$ belongs to $\mathcal R$. Moreover, $\widehat{\rho}_J=R/H^4\leq R/b$. Hence, $R_J\leq R/b$.

It follows that if $R_J=R$, every interior vertex of $J$ was ineligible in $I$. At the same scale, its score is unchanged even though the request has changed. Thus, $m_J>2m_I$. Since scales never increase and are powers of $b$, any strict decrease is by a factor of at least $b$.
\end{proof}

\subsection{Bounding the Accumulated Charge}\label{sec:branch-charge}

By Lemma~\ref{lem:split-progress}, the minimum score more than doubles at each split that preserves the scale. A geometric series therefore bounds the sum of the minimum scores at a given scale by twice the last one. To sum over scales, we need to apply Lemma~\ref{lem:scale-sum} to a fixed vertex, even though the vertex attaining the minimum may change at every split.

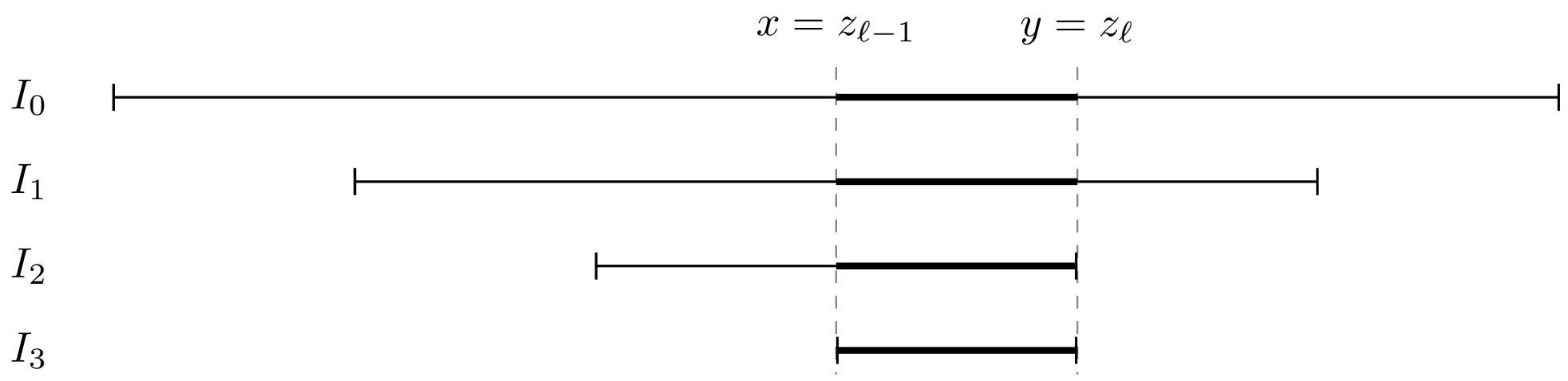
\begin{figure}[htbp]
    \centering
    \begin{tikzpicture}[every node/.style={font=\small}]
        \node at (6,0.55) {$x=z_{\ell-1}$};
        \node at (8,0.55) {$y=z_\ell$};

        \foreach \x in {6,8}{
            \draw[dashed,gray] (\x,0.25) -- (\x,-2.3);
        }

        \foreach \k/\a/\c in {0/0/12,1/2/10,2/4/8,3/6/8}{
            \node[anchor=east] at (-0.4,-0.7*\k) {$I_{\k}$};
            \draw[|-|,semithick]
                (\a,-0.7*\k) -- (\c,-0.7*\k);
            \draw[line width=1.6pt]
                (6,-0.7*\k) -- (8,-0.7*\k);
        }
    \end{tikzpicture}
    \caption{The intervals along a branch ending at
    $I_3=[\ell-1,\ell]$. The thick segment marks the same step
    of the original tour in each interval. Both $x$ and $y$
    are interior vertices of $I_0$ and $I_1$. In $I_2$, only
    $x$ is an interior vertex.}
    \label{fig:branch-step}
\end{figure}

\paragraph{Two fixed vertices suffice.}
Consider any root-to-leaf branch of the decomposition tree. Its leaf is a single step $[\ell-1,\ell]$ of the original tour. We write $x=z_{\ell-1}$ and $y=z_\ell$. Every proper ancestor of this leaf contains the step $[\ell-1,\ell]$ and at least one other step. Thus, at least one of $\ell-1$ and $\ell$ is an interior index of that ancestor (see Figure~\ref{fig:branch-step}). For every such ancestor $I$,
\begin{equation}
    m_I\leq\max\{\sigma_{R_I}(x),\sigma_{R_I}(y)\}.
    \label{eq:fixed-pair}
\end{equation}
The same pair $x,y$ works for every scale on the branch.

\begin{lemma}[Branch charge]\label{lem:branch-charge}
Let $\mathcal P$ be the set of nonleaf intervals on any root-to-leaf branch. Then
\[
    \sum_{I\in\mathcal P}2m_I\leq 60h|\mathcal R|<K_0.
\]
In particular, every branch contains at most $30|\mathcal R|$ splits.
\end{lemma}
\begin{proof}
Fix the branch and the vertices $x,y$ defined above. For each scale $R$ that occurs on the branch, all intervals of scale $R$ occur consecutively. Let $J$ be the last one. Reading these intervals in reverse order, their minimum scores are bounded by $m_J,m_J/2,m_J/4,\ldots$ by Lemma~\ref{lem:split-progress}. Hence, by inequality~\eqref{eq:fixed-pair},
\[
    \sum_{\substack{I\in\mathcal P\\ R_I=R}}2m_I
    \leq 4m_J
    \leq 4\max\{\sigma_R(x),\sigma_R(y)\}
    \leq 4\bigl(h+\gamma_R(x)+\gamma_R(y)\bigr),
\]
where the last inequality uses $0\leq\gamma_R(v)$ and $\sigma_R(v)\leq h+\gamma_R(v)$ for every $v\in V$. Summing over scales and applying Lemma~\ref{lem:scale-sum} to $x$ and $y$ gives
\[
    \sum_{I\in\mathcal P}2m_I
    \leq 4\bigl(h|\mathcal R|+7h|\mathcal R|+7h|\mathcal R|\bigr)
    =60h|\mathcal R|<K_0,
\]
since $K_0=hD=64h|\mathcal R|$. Each term on the left is at least $2h$, which proves the bound on the number of splits.
\end{proof}

\subsection{Bounding the Total Cost of the Detours}\label{sec:detour-cost}

By Lemma~\ref{lem:decomposition-properties}, each split uses at most $2b$ representatives and charges each child at most $2m_I$. Lemma~\ref{lem:branch-charge} therefore bounds the charge of every branch of the same decomposition by $K_0$. Applying Lemma~\ref{lem:encoding-cost} gives a single path $P$ certifying every group. It remains to bound the sum of the displacements in inequality~\eqref{eq:encoding-cost} over the entire decomposition.

\begin{proof}[Proof of Lemma~\ref{lem:certifying-path}]
Let $\mathcal I$ be the set of all nonleaf intervals, and put $\Psi:=\sum_{I\in\mathcal I}R_I$. Each interior index is marked exactly once. Each $I\in\mathcal I$ contributes at most $2b$ marked indices, each displaced by at most $2R_I/H^4$. Thus,
\begin{equation}
    2\sum_{\ell=1}^{m-1}d(z_\ell,w_\ell)
    \leq \frac{8b}{H^4}\Psi.
    \label{eq:total-displacement}
\end{equation}

To bound $\Psi$, recall that $R_I$ is obtained by rounding $\max\{|I|,\widehat{\rho}_I\}$ up to a power of $b$. Since $|I|\geq 2$ for $I\in\mathcal I$,
\[
    R_I\leq b|I|+b\widehat{\rho}_I.
\]
At any fixed depth, the intervals contain disjoint sets of steps, so their durations sum to at most $\tau_m<4n$. By Lemma~\ref{lem:branch-charge}, there are at most $30|\mathcal R|$ depths containing nonleaf intervals. Hence,
\[
    \sum_{I\in\mathcal I}b|I|\leq 120bn|\mathcal R|.
\]
For the inherited radii, each parent $I$ passes $R_I/H^4$ to at most $2b+1$ children, and the root inherits zero. It follows that
\[
    \sum_{I\in\mathcal I}b\widehat{\rho}_I
    \leq \frac{b(2b+1)}{H^4}\Psi
    \leq \frac{3}{16}\Psi,
\]
where we used $b\leq H$ and $H\geq 4$. Combining the two bounds gives $\Psi\leq 120bn|\mathcal R|+(3/16)\Psi$, and hence, $\Psi=O(bn|\mathcal R|)$.

Finally, by inequalities~\eqref{eq:encoding-cost} and~\eqref{eq:total-displacement},
\[
    C(P)\leq 2n+O\left(\frac{b^2|\mathcal R|}{H^4}\,n\right)
    =2n+O(n/H),
\]
since $b,|\mathcal R|\leq H$. Returning to the original edge costs, we obtain
\[
    C(P)\leq \bigl(2+O(1/H)\bigr)\mathrm{OPT}=O(\mathrm{OPT}).
    \qedhere
\]
\end{proof}
\section{The Linear Program and Its Rounding}\label{sec:lp}

The proof of Lemma~\ref{lem:certifying-path} starts from an optimal tree and constructs a single $s$--$t$ path of cost $O(\mathrm{OPT})$ certifying every group. Our goal is to find, without knowing this tree, a low-cost collection of $s$--$t$ paths that together certify every group. Such a collection suffices for GST. Indeed, by Lemma~\ref{lem:path-to-walk}, each path represents an $(r,r)$-walk visiting all the groups it certifies. Since these walks share $r$, a spanning tree of their union is feasible and costs at most the sum of the path costs. We formalize the propose as follows.

\begin{lemma}[Deterministic rounding]\label{lem:rounding}
Given the auxiliary graph $\mathcal D=(W,A)$ and its family of blocks $\mathcal B$, we can deterministically compute $s$--$t$ paths $P_1,\ldots,P_\ell$ that collectively certify every group and satisfy
\[
    \ell\leq q
    \qquad\text{and}\qquad
    \sum_{j=1}^{\ell} C(P_j)=O(bD\log q)\cdot\mathrm{OPT}.
\]
The algorithm runs in time polynomial in $|W|+|A|$ and the input length.
\end{lemma}

We solve a linear program (LP) once and extract one path from the resulting flow in each round. The key step is to show that when $k$ groups remain uncertified, we can find a path whose cost per newly certified group is $O(bD\,\mathrm{OPT}/k)$. Summing these costs over all groups gives the factor $\log q$.

\subsection{The Linear Program}\label{sec:lp-formulation}

We relax the problem of finding a minimum-cost $s$--$t$ path certifying every group. An integral solution specifies a path and, for each group, one arc on the path that certifies it.

\paragraph{Flow and group demands.} We assign each edge $e$ by a nonnegative variable $y_e$, indicating a unit $s$--$t$ flow. For each $i\in[q]$, let $A_i:=\{e\in A:i\in L_e\}$ be the set of arcs certifying $S_i$. We allow $S_i$ to distribute one unit of demand among these arcs. Let $x_{i,e}$ denote the amount assigned to $e\in A_i$. We require $x_{i,e}\leq y_e$ for each $i$ and $e\in A_i$. This constraint applies separately to each group, since the same arc may certify several groups.

\paragraph{Block constraints.} The inequalities $x_{i,e}\leq y_e$ alone allow a group to count the same flow more than once. Consider the block $B=\mathcal D(a,r,K_1)$ in Figure~\ref{fig:nested-blocks}, and suppose that both arcs shown inside $B$ certify $S_i$. Send half a unit of flow along the illustrated path and the other half along the direct arc $e_{B_0,r}$, which bypasses $B$. The two arcs inside $B$ could each receive half a unit of demand for $S_i$. Thus, $B$ could account for the entire demand of $S_i$ even though only half the flow enters $B$.

We therefore require that the total demand of each group within a block be at most the flow entering that block. Let $\delta^+(\xi)$ denote the set of arcs leaving node $\xi$. For each $B\in\mathcal B$ and $i\in[q]$, we write
\[
    Y_B:=\sum_{e\in A(B)\cap\delta^+(s_B)}y_e,
    \qquad
    X_{i,B}:=\sum_{e\in A(B)\cap A_i}x_{i,e}.
\]
Since several blocks may share $s_B$, only arcs belonging to $B$ contribute to $Y_B$. The \emph{block constraint} $X_{i,B}\leq Y_B$ limits the combined demand on the two arcs in our example to $1/2$. For a singleton block $e\in A_i$, it reduces to $x_{i,e}\leq y_e$.

Hence, the resulting linear program is
\begin{equation}
\label{eq:lp}
\begin{aligned}
    F:=\min\quad & \sum_{e\in A} C_e y_e\\
    \text{subject to}\quad
    & y \text{ is a nonnegative unit $s$--$t$ flow in $\mathcal D$},\\
    & \sum_{e\in A_i}x_{i,e}=1
        && (i\in[q]),\\
    & X_{i,B}\leq Y_B
        && (i\in[q],\ B\in\mathcal B),\\
    & x_{i,e}\geq 0
        && (i\in[q],\ e\in A_i).
\end{aligned}
\end{equation}

\begin{observation}\label{obs:lp-cost}
Every $s$--$t$ path certifying all groups induces a feasible solution to~\eqref{eq:lp} of the same cost. In particular, $F=O(\mathrm{OPT})$.
\end{observation}
\begin{proof}
We send one unit of flow along such a path $P$. For each $i\in[q]$, assign the entire demand of $S_i$ to one arc $e_i\in P\cap A_i$. Consider any block $B$. If $e_i\notin A(B)$, then $X_{i,B}=0$. Otherwise, $P$ enters $B$ and uses exactly one arc of $A(B)$ leaving $s_B$ by Lemma~\ref{lem:block-traversal}. Hence, $X_{i,B}=Y_B=1$. The resulting solution is feasible and has cost $C(P)$. Applying this construction to the path in Lemma~\ref{lem:certifying-path} gives the bound on $F$.
\end{proof}

Each recursive block introduces at least one direct arc of its own, so $|\mathcal B|\leq 2|A|$ including singleton blocks. Thus, LP~\eqref{eq:lp} has polynomial size in $|W|+|A|$ and the input length. We compute an optimal basic solution $(y,x)$ and use it throughout the remainder of this section.

\subsection{Sampling a Path from the Flow}\label{sec:sampling}

We first use the flow $y$ to define a distribution over $s$--$t$ paths. In Section~\ref{sec:certification-probability}, we use the assignment $x$ to bound the probability that a path drawn from this distribution certifies a given group.

For each node $\xi$, let $f_\xi:=\sum_{e\in\delta^+(\xi)}y_e$ be its total outflow. Independently at each node $\xi$ with $f_\xi>0$, select one outgoing arc, choosing $e\in\delta^+(\xi)$ with probability $p_e:=y_e/f_\xi$. Starting at $s$, follow the selected arcs to generate a random path $P$. Flow conservation ensures that every node reached other than $t$ has positive outflow. Since $\mathcal D$ is acyclic, $P$ reaches $t$.

\begin{lemma}[Marginal probabilities]
\label{lem:flow-marginals}
For every arc $e\in A$ and every block $B\in\mathcal B$,
\[
    \Pr[e\in P]=y_e
    \qquad\text{and}\qquad
    \Pr[P\text{ enters }B]=Y_B.
\]
In particular, $\mathbb E[C(P)]=F$.
\end{lemma}
\begin{proof}
We prove the first identity by processing the nodes in topological order. It holds for arcs leaving $s$ since $f_s=1$. For any other node $\xi\neq t$, the events of reaching $\xi$ along its different incoming arcs are mutually exclusive. By induction, their probabilities sum to the inflow at $\xi$, which equals $f_\xi$. If $f_\xi=0$, the path never reaches $\xi$. Otherwise, the choice at $\xi$ is independent of the event of reaching it, so each outgoing arc $e$ is used with probability $f_\xi p_e=y_e$.

By Lemma~\ref{lem:block-traversal}, a path entering $B$ uses exactly one arc in $A(B)\cap\delta^+(s_B)$. Summing the probabilities of using these arcs gives $Y_B$. Finally, $\mathbb E[C(P)]=\sum_{e\in A}C_e y_e=F$ by linearity of expectation.
\end{proof}

\paragraph{Sampling within a block.} Fix a block $B$ with $Y_B>0$. Condition on $P$ entering $B$ and retain only the subpath from $s_B$ to $t_B$ inside $B$. Let $P_B$ denote a random path with this conditional distribution. In particular, $P_{B_0}$ has the same distribution as $P$.

Suppose $B$ is recursive. Recall from Section~\ref{sec:dag-structure} that contracting each child traversal to a single arc gives a \emph{local path}. We identify this path with the ordered sequence $\Gamma=(B_1,\ldots,B_k)$ of children traversed by $P_B$. The next lemma allows us to sample in two stages. We first determine which children to traverse and then independently choose how to traverse each one.

\begin{lemma}[Conditional independence]\label{lem:conditional-independence}
Let $B$ be a recursive block with $Y_B>0$. Conditional on the local path $\Gamma=(B_1,\ldots,B_k)$, the subpaths of $P_B$ inside $B_1,\ldots,B_k$ are mutually independent. For each $j\in[k]$, the subpath inside $B_j$ has the same distribution as $P_{B_j}$.
\end{lemma}
\begin{proof}
For any block $B$ with $Y_B>0$, each arc $e\in A(B)\cap\delta^+(s_B)$ is the first arc of $P_B$ with probability $y_e/Y_B$ by Lemma~\ref{lem:flow-marginals}. Conditioning on entry into $B$ leaves the choices at its interior nodes unchanged, since entry depends only on the choice at $s_B$ and those at earlier nodes in topological order.

Now suppose $B$ is recursive and $\xi$ is either $s_B$ or a layer node of $B$. Let $f_B(\xi)$ be the total flow on the arcs of $A(B)$ leaving $\xi$. Thus, $f_B(s_B)=Y_B$, and $f_B(\xi)=f_\xi$ at every layer node. Group these arcs by the child they enter. The arcs entering a child $B'$ carry a total flow of $Y_{B'}$. Upon reaching $\xi$, we may first choose $B'$ with probability $Y_{B'}/f_B(\xi)$ and then choose its first arc $e$ with probability $y_e/Y_{B'}$. Indeed,
\[
    \frac{Y_{B'}}{f_B(\xi)}\cdot\frac{y_e}{Y_{B'}}
    =\frac{y_e}{f_B(\xi)},
\]
as required by the sampling rule for $P_B$.

Once $B'$ is chosen, the next node on the local path is $t_{B'}$, regardless of the route taken inside $B'$. We may therefore defer all choices within the selected children, including their first arcs, until the entire local path is fixed. These choices are independent across children because their sources are distinct and their interiors are disjoint. Within each child $B'$, the first arc and all subsequent arcs are sampled exactly as in $P_{B'}$.
\end{proof}

\subsection{The Probability of Certifying a Group}\label{sec:certification-probability}

Fix a group $S_i$. By Lemma~\ref{lem:flow-marginals} and the constraints for singleton blocks,
\[
    \mathbb E\left[|P\cap A_i|\right]
    =\sum_{e\in A_i}y_e
    \geq\sum_{e\in A_i}x_{i,e}=1.
\]
This lower bound on the expected number of certifying arcs does not by itself give a useful lower bound on the probability of using even one such arc. Indeed, many certifying arcs may occur together on a path that is sampled with small probability. To control the effect of repeated certifications, we use the block constraints and argue by induction on the height of a block, in the spirit of the rounding analysis of Garg, Konjevod, and Ravi~\cite{GKR00}.

For each block $B$ with $Y_B>0$, we define
\[
    \eta_B:=\frac{X_{i,B}}{Y_B}.
\]
This is the demand for $S_i$ assigned to $B$ per unit of flow entering $B$. The block constraints ensure that $0\leq\eta_B\leq 1$. We now relate $\eta_B$ to the probability that $P_B$ certifies $S_i$.

\begin{lemma}[Certification probability]\label{lem:certification-probability}
For every block $B$ with $Y_B>0$,
\[
    \Pr[P_B\text{ certifies }S_i]
    \geq\frac{\eta_B}{1+(2b+1)\operatorname{ht}(B)}.
\]
\end{lemma}
\begin{proof}
Let $M_j:=1+(2b+1)j$. We prove the bound $\eta_B/M_j$ by induction on $j=\operatorname{ht}(B)$. If $j=0$, then $B$ consists of a single arc $e$. If $\eta_B>0$, then $e\in A_i$, so $P_B$ certifies $S_i$ with probability one. If $\eta_B=0$, the bound is immediate.

Suppose now that $j\geq 1$, and let $\Gamma$ be the local path of $P_B$. We first relate $\eta_B$ to the corresponding quantities for the children on $\Gamma$.

\paragraph{Demand along the local path.} The probability that a child $B'$ appears on $\Gamma$ is the probability that $P$ enters $B'$ conditional on entering $B$. Since entering $B'$ implies entering $B$, Lemma~\ref{lem:flow-marginals} gives
\[
    \Pr[B'\in\Gamma]
    =\Pr[P\text{ enters }B'\mid P\text{ enters }B]
    =\frac{Y_{B'}}{Y_B}.
\]
Let $\eta(\Gamma):=\sum_{B'\in\Gamma}\eta_{B'}$. The children partition $A(B)$ by equality~\eqref{eq:block-partition}, so their demands sum to $X_{i,B}$. Children with zero flow have zero demand and never appear on $\Gamma$. Consequently,
\begin{equation}
    \mathbb E[\eta(\Gamma)]
    =\sum_{\substack{B'\in\operatorname{ch}(B)\\Y_{B'}>0}}
      \frac{Y_{B'}}{Y_B}\cdot\frac{X_{i,B'}}{Y_{B'}}
    =\frac{X_{i,B}}{Y_B}
    =\eta_B.
    \label{eq:expected-demand}
\end{equation}
Although $\eta(\Gamma)$ may exceed one, each child contributes at most one. By Lemma~\ref{lem:block-traversal}, every local path therefore satisfies
\begin{equation}
    \eta(\Gamma)\leq|\Gamma|\leq 2b+1.
    \label{eq:local-demand}
\end{equation}

\paragraph{Certification along the local path.} Fix a realization of $\Gamma$. Each child $B'\in\Gamma$ has height at most $j-1$, so the induction hypothesis gives
\[
    \Pr[P_{B'}\text{ certifies }S_i]\geq \eta_{B'}/M_{j-1}.
\]
By Lemma~\ref{lem:conditional-independence}, this bound holds for the subpath inside $B'$ even after conditioning on $\Gamma$, and the child subpaths are conditionally independent. The path $P_B$ fails to certify $S_i$ exactly when all these subpaths fail. Hence,
\begin{align*}
    \Pr[P_B\text{ certifies }S_i\mid\Gamma]
    &\geq 1-\prod_{B'\in\Gamma}
        \left(1-\frac{\eta_{B'}}{M_{j-1}}\right)\\
    &\geq 1-\exp\left(-\frac{\eta(\Gamma)}{M_{j-1}}\right).
\end{align*}

\paragraph{Averaging over local paths.} To apply equality~\eqref{eq:expected-demand}, we derive a lower bound that is linear in $\eta(\Gamma)$. Using $1-e^{-z}\geq z/(1+z)$ for $z\geq 0$ and inequality~\eqref{eq:local-demand}, we obtain
\[
    \Pr[P_B\text{ certifies }S_i\mid\Gamma]
    \geq\frac{\eta(\Gamma)}{M_{j-1}+\eta(\Gamma)}
    \geq\frac{\eta(\Gamma)}{M_{j-1}+2b+1}
    =\frac{\eta(\Gamma)}{M_j}.
\]
Thus, each level adds only $2b+1$ to the denominator. Taking expectations over $\Gamma$ gives
\[
    \Pr[P_B\text{ certifies }S_i]
    \geq\frac{\mathbb E[\eta(\Gamma)]}{M_j}
    =\frac{\eta_B}{M_j}.\qedhere
\]
\end{proof}

\begin{corollary}\label{cor:group-probability}
Let $M:=1+(2b+1)(D+1)$. For every $i\in[q]$,
\[
    \Pr[P\text{ certifies }S_i]\geq\frac{1}{M}
    =\Omega\left(\frac{1}{bD}\right).
\]
\end{corollary}
\begin{proof}
The root block $B_0$ contains all arcs of $\mathcal D$, so $X_{i,B_0}=Y_{B_0}=1$. The claim follows from Lemma~\ref{lem:certification-probability} since $\operatorname{ht}(B_0)\leq D+1$ and $P_{B_0}$ has the same distribution as $P$.
\end{proof}

A union bound over the groups and Markov's inequality for the total cost show that sampling $O(bD\log q)$ paths independently already yields a randomized $O(bD\log q)$-approximation for GST with constant success probability. What remains to do is to derandomize the rounding process.

\subsection{Deterministic Rounding}\label{sec:deterministic-rounding}

We select one path in each round. Let $U\subseteq[q]$ index the groups still uncertified at the start of a round, and write $k:=|U|>0$. For a path or a path prefix $Q$, let
\[
    J_U(Q):=\{i\in U:Q\text{ certifies }S_i\}.
\]
By Corollary~\ref{cor:group-probability} and linearity of expectation, $\mathbb E[|J_U(P)|]\geq k/M$. Since $\mathbb E[C(P)]=F$, it follows that
\[
    \frac{\mathbb E[C(P)]}{\mathbb E[|J_U(P)|]}
    \leq\frac{MF}{k}.
\]
We use the method of conditional expectations to fix the path one arc at a time while preserving this bound on the ratio.

\paragraph{Completing a prefix.} Suppose we have fixed a prefix $Q$ from $s$ to a node $\xi$ and complete it at random using the transition probabilities $p_e$. Let $\widehat C(\xi)$ be the expected cost of the suffix from $\xi$ to $t$, and let $\alpha_i(\xi)$ be the probability that this suffix certifies $S_i$. The ratio of the expected cost of the completed path to the expected number of newly certified groups is
\begin{equation}
    \Phi(Q):=
    \frac{C(Q)+\widehat C(\xi)}
         {|J_U(Q)|+\displaystyle\sum_{i\in U\setminus J_U(Q)}
          \alpha_i(\xi)}.
    \label{eq:rounding-ratio}
\end{equation}
Each group in $J_U(Q)$ contributes exactly one to the denominator, even if the suffix certifies it again. Each $i\in U\setminus J_U(Q)$ contributes $\alpha_i(\xi)$.

\paragraph{Computing the suffix values.} The suffix values are independent of $U$, so we compute them once in reverse topological order and reuse them in every round. Restrict attention to arcs with positive flow and their endpoints. At $t$ we have $\widehat C(t)=\alpha_i(t)=0$. At every other node $\xi$, conditioning on the first arc of the suffix gives
\begin{equation}
\label{eq:suffix-values}
\begin{aligned}
    \widehat C(\xi)
    &=\sum_{e=(\xi,\xi')}p_e\bigl(C_e+\widehat C(\xi')\bigr),\\
    \alpha_i(\xi)
    &=\sum_{e=(\xi,\xi')}p_e
    \begin{cases}
        1 & \text{if }i\in L_e,\\
        \alpha_i(\xi') & \text{otherwise}.
    \end{cases}
\end{aligned}
\end{equation}

\paragraph{Choosing the next arc.} Start with the empty prefix at $s$. At each step, consider every arc $e$ of positive flow leaving the last node of the current prefix $Q$. We write $Qe$ for the extension of $Q$ by $e$. Among the extensions for which the denominator in equality~\eqref{eq:rounding-ratio} is positive, choose one minimizing $\Phi(Qe)$. Break ties according to a fixed ordering of the arcs and repeat until the path reaches $t$.

\begin{lemma}[Extracting a single path]\label{lem:one-path}
The rule above is well defined and returns an $s$--$t$ path $Q$ that certifies at least one new group and satisfies
\[
    \frac{C(Q)}{|J_U(Q)|}\leq\frac{MF}{k}.
\]
\end{lemma}
\begin{proof}
At the empty prefix, the numerator of equality~\eqref{eq:rounding-ratio} is $F$ and the denominator is at least $k/M$. Thus, the initial ratio is at most $MF/k$.

Let $Q$ be a prefix ending at $\xi\neq t$ with positive denominator. For each outgoing arc $e$ of positive flow, we write $a_e$ and $d_e$ for the numerator and denominator of equality~\eqref{eq:rounding-ratio} evaluated at $Qe$. Conditioning on the next arc expresses the numerator and denominator at $Q$ as $\sum_e p_e a_e$ and $\sum_e p_e d_e$, respectively. In particular, some $d_e$ is positive, and
\[
    \Phi(Q)=\frac{\sum_e p_e a_e}{\sum_e p_e d_e}
    \geq\frac{\sum_{e:\,d_e>0}p_e a_e}{\sum_{e:\,d_e>0}p_e d_e}
    \geq\min_{e:\,d_e>0}\frac{a_e}{d_e}.
\]
The first inequality drops nonnegative terms from the numerator. The second follows because the middle ratio is a weighted average of $a_e/d_e$ with weights $p_e d_e$.

Thus, the chosen extension keeps the denominator positive and never increases $\Phi$. When $Q$ reaches $t$, we have $\widehat C(t)=\alpha_i(t)=0$ for all $i$. Hence, $|J_U(Q)|>0$ and $\Phi(Q)=C(Q)/|J_U(Q)|\leq MF/k$.
\end{proof}

\begin{proof}[Proof of Lemma~\ref{lem:rounding}]
We initialize $U=[q]$. In each round, we extract a path $P$ by Lemma~\ref{lem:one-path} and remove $J_U(P)$ from $U$. Each round certifies at least one new group, so after at most $q$ rounds the selected paths collectively certify every group.

We bound the total cost by the standard harmonic sum argument for Set Cover. A round that reduces the number of uncertified groups from $k$ to $k-j$ costs at most
\[
    MF\frac{j}{k}\leq MF\sum_{a=k-j+1}^{k}\frac{1}{a}.
\]
As the number of uncertified groups decreases from $q$ to zero, each index in $[q]$ occurs in exactly one of these sums. Thus, the paths $P_1,\ldots,P_\ell$ selected by the algorithm satisfy
\[
    \sum_{j=1}^{\ell}C(P_j)
    \leq MF\sum_{a=1}^{q}\frac{1}{a}
    \leq MF(1+\ln q)
    =O(bD\log q)\cdot\mathrm{OPT},
\]
where the last step uses $M=O(bD)$ and Observation~\ref{obs:lp-cost}.

\paragraph{Running time.} We solve the LP once, compute equalities~\eqref{eq:suffix-values} once, and perform at most $q$ rounds. Each round takes a polynomial number of arithmetic operations. To bound their bit complexity, recall that the optimal basic solution has polynomial bit length, as do the transition probabilities $p_e$. Since a path uses each arc at most once, the product of the denominators of all $p_e$ is a common denominator for all suffix probabilities. Multiplying it by a common denominator for the arc costs suffices for all expected suffix costs. Both products have polynomial bit length, and every suffix cost is bounded by $\sum_{e\in A}C_e$. Thus all computations and comparisons can be performed exactly in polynomial time.
\end{proof}

\section{Proof of Theorem~\ref{thm:main}}\label{sec:proof}

In this section, we finish the proof of Theorem~\ref{thm:main}. We recall from Section~\ref{sec:overview-walks} that it suffices to find a collection of $(r,r)$-walks of small total cost that collectively visit every group. We obtain such a collection by solving a single LP on the auxiliary DAG and applying the deterministic rounding procedure of Section~\ref{sec:lp}. The complete algorithm is presented in Algorithm~\ref{alg:gst}.

\begin{algorithm}[H]
\caption{Deterministic approximation for rooted Group Steiner Tree}
\label{alg:gst}
\begin{algorithmic}[1]
    \Statex \textbf{Input}\quad A preprocessed rooted GST instance and $0<\varepsilon\leq 1$.
    \State $h\gets\lceil\log\log(4n)\rceil$,
        \quad $b\gets 2^{\lceil\varepsilon h\rceil}$,
        \quad $D\gets 64\lceil\log_b(4n)\rceil$,
        \quad $K_0\gets hD$.
    \State Compute all-pairs shortest paths and the prices of Section~\ref{sec:prices}.
    \State Construct $\mathcal D(r,r,K_0)$ and its family of blocks as in Section~\ref{sec:dag}.
    \State Solve LP~\eqref{eq:lp} for an optimal basic solution $(y,x)$.
    \State Compute the suffix values $\widehat C$ and $\alpha_i$ for all $i\in[q]$ using equalities~\eqref{eq:suffix-values}.
    \State $U\gets[q]$, \quad $\mathcal P\gets\emptyset$.
    \While{$U\neq\emptyset$}
        \State Initialize $P$ to the empty path at $s$.
        \While{$P$ does not end at $t$}
            \State Choose $e$ minimizing $\Phi(Pe)$ over extensions with $y_e>0$ and positive denominator.
            \State $P\gets Pe$.
        \EndWhile
        \State $\mathcal P\gets\mathcal P\cup\{P\}$,
            \quad $U\gets U\setminus J_U(P)$.
    \EndWhile
    \State For each $P\in\mathcal P$, realize its $(r,r)$-walk $W_P$ in $G$ using shortest paths.
    \State \Return a spanning tree of $\bigcup_{P\in\mathcal P} W_P$.
\end{algorithmic}
\end{algorithm}

\begin{proof}
Since $0<\varepsilon\leq 1$, we have $2\leq b\leq H$ and $b\leq 2H^\varepsilon=O(\log^\varepsilon n)$. Moreover, $\log b\geq\varepsilon h$, so
\[
    D=O\left(\frac{\log n}{\varepsilon h}\right)
    =O\left(\frac{\log n}{\varepsilon\log\log n}\right)
    \qquad\text{and}\qquad
    K_0=hD=O\left(\frac{\log n}{\varepsilon}\right).
\]

By Lemmas~\ref{lem:path-to-walk} and~\ref{lem:rounding}, the walks $W_P$ collectively visit every group. Their union is connected because every walk contains $r$. Thus, the returned tree $T$ is feasible and satisfies
\[
    c(T)\leq\sum_{P\in\mathcal P}C(P)
    =O(bD\log q)\cdot\mathrm{OPT}
    =O\left(\frac{\log^{1+\varepsilon} n\log q}
                 {\varepsilon\log\log n}\right)\cdot\mathrm{OPT}.
\]
Undoing the zero-cost contractions preserves this bound.

All steps are deterministic. By Lemmas~\ref{lem:dag-size} and~\ref{lem:rounding}, the total running time is
\[
    2^{O(K_0)}\operatorname{poly}(n,q)
    =n^{O(1/\varepsilon)}\operatorname{poly}(q). \qedhere
\]
\end{proof}

\paragraph{AI Methodology.} The proof was discovered by GPT-6.3 Astra. The authors also used ChatGPT and Claude to assist with the writing of this manuscript. The authors assume full responsibility for all contents.

\bibliographystyle{alpha}
\bibliography{references}

\end{document}